\documentclass[%
 reprint,
superscriptaddress,
 amsmath,amssymb,
 aps,
 mathtools,amsthm,
]{revtex4-2}

\usepackage{graphicx}
\usepackage{graphics}
\usepackage{bm}
\usepackage{hyperref}
\hypersetup{
    colorlinks,
    linkcolor={red!50!black},
    citecolor={blue!50!black},
    urlcolor={blue!80!black}
}
\usepackage{xcolor}
\usepackage{amsmath,amsfonts,amssymb}
\usepackage{mathtools}
\usepackage{dsfont}
\usepackage{braket}
\usepackage[mathscr]{euscript}
\usepackage{amsthm}
\usepackage{comment}

\DeclarePairedDelimiterX{\norm}[1]{\lVert}{\rVert}{#1}

\newcommand{\ee}{\mathrm{e}\mkern1mu}

\newtheorem{theorem}{Theorem}

\newtheorem{proposition}[theorem]{Proposition}

\newcommand{\R}{\raggedright\hspace{0pt}}

\renewcommand*{\imath}{\mathrm{i}}                              
\newcommand*{\comm}[2]{\left[#1,#2\right]}                     
\newcommand*{\acomm}[2]{\left\{#1,#2\right\}}                  
\newcommand*{\Tr}{\operatorname{Tr}}
\newcommand*{\liesu}[1][n]{\mathfrak{su}(#1)}
\newcommand*{\Amat}{\mathbf{A}}                                 
\newcommand*{\Nmat}{\mathbf{N}}                                 
\newcommand*{\bvec}{\vec{\beta}}                                
\newcommand*{\xvec}{\vec{x}}                                    
\newcommand*{\thvec}{\vec{\theta}}                              
\DeclarePairedDelimiter\abs{\lvert}{\rvert}
\newcommand{\citationneeded}[1][]{\textsuperscript{\color{blue} [citation needed]}}

\UseRawInputEncoding
\begin{document}

\preprint{APS/123-QED}
\title{Polynomial Matrix Inequalities for the Identification of Markovian Open Quantum Systems} 


\author{Waqas Parvaiz}
\email{parvawaq@fel.cvut.cz}
\affiliation{%
Department of Computer Science,
 Czech Technical University in Prague, Czech Republic
}


\author{Ales Wodecki}
\email{wodecki.ales@fel.cvut.cz}
\affiliation{%
Department of Computer Science,
 Czech Technical University in Prague, Czech Republic 
}%

\author{Georgios Korpas}
\email{georgios.korpas@hsbc.com.sg}
\affiliation{%
Quantum Technologies Group, The Hongkong and Shanghai Banking Corporation, Singapore 
}%
\affiliation{%
Department of Computer Science,
 Czech Technical University in Prague, Czech Republic
}


\author{Jakub Marecek}%
 \email{jakub.marecek@fel.cvut.cz}
\affiliation{%
Department of Computer Science,
 Czech Technical University in Prague, Czech Republic 
}%

\begin{abstract}
The generator of a Markovian open quantum system is physical only if its Kossakowski matrix is positive semidefinite, and a method that identifies such a generator from data must either impose this condition or check it afterwards. We formulate the identification of Gorini--Kossakowski--Sudarshan--Lindblad (GKSL) generators as an optimisation problem with polynomial matrix inequalities, and solve it by the moment--sum-of-squares hierarchy and its sparse variants, as implemented in the package \texttt{pysparsepmi}. Each computation returns a lower bound on the misfit, together with pseudo-moments from which the minimisers may be read off. A positive bound certifies that no GKSL generator reproduces the data; a vanishing one comes with the nearest physical generator. A qubit that does not heat lies on the boundary of the GKSL cone, and more than half of its noisy estimates are then unphysical even when the noise is slight; imposing positivity reduces the error of its dissipative parameters by as much as two fifths. The benefit grows with the number of levels. For a ladder of $N$ levels that relaxes and dephases, positivity recovers the generator from at most eight random preparations for every $N\le6$, whereas least squares without it requires $N^2$, and when the preparations are plentiful it still divides the error of the dissipative parameters by a factor that grows with $N$. We also certify confidence regions confined to the physical generators, the order of a model with a hidden mode, the distances of recorded dynamics from the semigroups and the divisible families, and the physicality of a noise model at every value of a bias; in the last case the chordal sparsity of the Kossakowski matrix keeps the certificate small for chains of up to $48$ qubits.
\end{abstract}

\maketitle

\section{Introduction}

Before the noise in a quantum device can be controlled it has to be characterised. In the Markovian regime the dynamics of an open quantum system is generated by the master equation of Gorini, Kossakowski and Sudarshan~\cite{GKS1976} and of Lindblad~\cite{Lindblad1976}, both of 1976, which describes, among many other systems, optical cavities with photon loss~\cite{WallsMilburn2008}, trapped ions~\cite{Leibfried2003} and superconducting qubits~\cite{Gambetta2008}. To identify an open system is then to estimate a Hamiltonian and a Kossakowski matrix from measured data~\cite{Zhang2015, Popovych2024, Parvaiz2025}. The Hamiltonian need only be Hermitian and traceless, and these are linear conditions. The Kossakowski matrix must in addition be positive semidefinite, for otherwise the dynamics it generates is not completely positive~\cite{Lindar2020lecture}.

It is this last condition that causes most of the trouble. Estimators taken over from classical system identification, such as least squares on the dynamics of the coherence vector or the eigensystem realisation algorithm~\cite{Zhang2015}, ignore it, and their estimates from finite data then fall outside the set of physical generators; in the examples of Sec.~\ref{sec:single} a quarter of them do, and for a qubit that does not heat more than half. Popovych et al.~\cite{Popovych2024} impose the condition as polynomial inequalities on the principal minors of the Kossakowski matrix, and certify the global optimum of the resulting polynomial optimisation problem, but the number of minors grows exponentially with the dimension. Numerical work on the problem has generally given up one of three things: the nonlinearity of the model in its unknowns, the nonconvexity of the objective, or the semidefinite constraint itself.

We keep the constraint as it stands, as a polynomial matrix inequality (PMI), that is to say a symmetric matrix whose entries are polynomials in the unknowns and which is required to be positive semidefinite. Identification then becomes regression under a shape constraint, in the manner of shape-constrained regression with sums of squares~\cite{shape_constrained_regression_curmei}, and the matrix moment--sum-of-squares (SOS) hierarchy~\cite{scherer2006matrix, henrion2006convergent} supplies a sequence of semidefinite programmes whose values bound its optimum from below. We attach some weight to these bounds. A positive lower bound on the misfit certifies that no GKSL generator reproduces the data, which is more than can be said of a solver that has merely failed to find one; a vanishing bound comes with pseudo-moments from which the nearest physical generator can be read off. In its dense form the hierarchy is expensive, but the structures that make the identification of open systems large, such as local dissipation, light cones and long records, are those which its sparse variants exploit: the chordal decomposition of sparse PMIs~\cite{Zheng2023}, correlative~\cite{waki2006sums} and term~\cite{TSSOS, miller2024sparse} sparsity, and the lifting of intermediate states~\cite{balada2025global, balada2026composition}. We use the package \texttt{pysparsepmi}~\cite{pysparsepmi}, which implements these relaxations in Python, with a modelling layer close to that of CVXPY.

The positivity of the Kossakowski matrix is also a source of information. Kalev, Kosut and Deutsch~\cite{kalev2015quantum} observed that in state tomography the positivity of a density matrix of low rank, imposed and nothing more, recovers it from far fewer measurements than its dimension would suggest. Much the same holds for generators. The noise of most devices is due to a few jump operators, so that the Kossakowski matrix has low rank while its order, $N^2-1$, grows with the number of levels; the more levels, the more positivity saves.

The paper makes the following contributions.
\begin{itemize}
\item We formulate the recovery of a GKSL generator from an estimate, and its fit to time series, as problems with PMIs, and we state where the matrix inequality is genuinely polynomial and where it is linear (Sec.~III and Tables~\ref{tab:examples} and~\ref{tab:complexity}).
\item For a single qubit we certify, estimate by estimate, whether a generator is physical, we show how much positivity reduces the error of a noisy estimate, and we construct confidence regions confined to the physical generators (Sec.~\ref{sec:single}).
\item We certify how much a set of experiments determines, with and without complete positivity, and we show that for a ladder of $N$ levels positivity reduces the number of preparations needed from $N^2$ to seven or eight for $3\le N\le6$. We also recover all the global minimisers when the data admit several, as they do under aliasing (Sec.~\ref{sec:recovery}).
\item Beyond the convex case, we certify the order of a model with a hidden mode, and the distances of recorded dynamics from the semigroups and from the CP- and P-divisible families (Sec.~\ref{sec:nonconvex}).
\item We certify the physicality of a noise model at every value of a bias, and show that the chordal decomposition keeps this computation tractable for long chains of qubits (Sec.~\ref{sec:sparsity}).
\end{itemize}
Section~\ref{sec:background} recalls open quantum systems, semidefinite programming, the moment--SOS hierarchy, PMIs and sparsity, and Sec.~\ref{sec:conclusion} concludes. The models used in the examples are collected in Appendix~\ref{app:models}, and the notation in Appendix~\ref{app:notation}.

\section{Background}\label{sec:background}

\subsection{Open quantum systems}\label{sec:oqs}

The state $\rho$ of an isolated system with the Hilbert space $\mathcal H$, of dimension $N$, evolves by the Liouville--von Neumann equation
\begin{equation}
    \dot \rho(t) = -\imath\comm{H}{\rho(t)},
\end{equation}
where $H$ is the Hamiltonian. Let $F_1,\dots,F_n$, with $n=N^2-1$, be an orthonormal basis of the traceless Hermitian matrices, $\Tr(F_jF_k)=\delta_{jk}$, which generate the Lie algebra $\liesu[N]$; we use the generalised Gell-Mann matrices, which for a qubit are the normalised Pauli matrices $F_j=\sigma_j/\sqrt2$. A traceless Hamiltonian is then
\begin{equation}\label{eq:Hamiltonian_decomposition}
    H = \sum_{j=1}^{n} \theta_{j}F_{j},
\end{equation}
and $\thvec=(\theta_1,\dots,\theta_n)^\top$ are parameters we wish to identify. When the system interacts with an environment its dynamics is a good deal more complicated~\cite{Breuer_Petruccione_2010a, de2017dynamics, breuer2016colloquium, Lindar2020lecture}. Many descriptions are possible, according to the approximations one is prepared to make, and, as we have shown in~\cite{Parvaiz2025}, they can be brought to the GKSL form~\cite{GKS1976, Lindblad1976} of Markovian dynamics~\cite{LI20181}. Of its two common forms, that of Lindblad, with jump operators, is the more familiar, but the canonical form of Gorini, Kossakowski and Sudarshan is better suited to identification, since its coefficients are unique~\cite{Hall2014}:
\begin{equation}\label{eq:gks}
    \dot \rho = -\imath\comm{H}{\rho} + \sum_{j,k=1}^{n} \gamma_{jk}\Big(F_{j}\rho F_{k} - \tfrac{1}{2}\acomm{F_{k}F_{j}}{\rho} \Big),
\end{equation}
with $\Tr H=0$. The Kossakowski matrix $\gamma=(\gamma_{jk})$ is Hermitian and carries all the information about the irreversible part of the dynamics, and we wish to identify its entries as well. The dynamics is completely positive if and only if $\gamma\succeq0$~\cite{Lindar2020lecture}. In the Lindblad form, with jump operators $L_l=c_{0l}I+\sum_jc_{jl}F_j$, one has $\gamma=\sum_lc_lc_l^\dagger$, the multiples of the identity contributing only to the Hamiltonian; the rank of $\gamma$ is the least number of jump operators.

As shown in~\cite{Alicki_Lendi_2014, Zhang2015}, the coherence vector $x_j=\Tr(F_j\rho)$ obeys an affine linear equation, and with controls a bilinear one. With $H(t)=\sum_j\theta_jF_j+\sum_ku_k(t)F_k$, where the controls have been re-expanded in the basis, we showed in~\cite{Parvaiz2025} that
\begin{equation}\label{eq:lds}
    \dot{\xvec}(t) = \Amat\xvec(t) + \bvec + \sum_{j=1}^{n}\Nmat_{j}u_{j}(t)\xvec(t),
\end{equation}
where, with the antisymmetric and the symmetric structure constants $f_{jkl}$ and $g_{jkl}$ of the basis and $z_{jkl}=f_{jkl}+\imath g_{jkl}$,
\begin{equation}\label{eq:Abeta}
    \begin{aligned}
        \Amat_{jk} &= -\sum_{l}\theta_{l}f_{jkl} - \sum_{l,m}\gamma_{lm}D^{(j,k)}_{lm},\\
        D^{(j,k)}_{lm} &= \frac{1}{4}\sum_{r}\big(z_{lrk}f_{jmr} + \bar z_{mrk}f_{jlr}\big),\\
        \beta_{j} &= \frac{\imath}{N} \sum_{k,l}\gamma_{kl}f_{jkl},\qquad (\Nmat_j)_{kl}=-f_{jkl},
    \end{aligned}
\end{equation}
all sums running from $1$ to $n$. Equivalently, $\Amat_{jk}=\Tr(F_j\mathcal L(F_k))$ and $\beta_j=\Tr(F_j\mathcal L(I/N))$, where $\mathcal L$ denotes the right-hand side of~\eqref{eq:gks}. Both $\Amat$ and $\bvec$ are real and linear in $(\thvec,\gamma)$. To bring~\eqref{eq:lds} into the standard bilinear form one appends a constant $1$ to $\xvec$ and the column $\bvec$ to $\Amat$.

Write $\gamma=R+\imath S$, with $R$ real symmetric and $S$ real antisymmetric. Since $f_{jkl}$ is antisymmetric in $(k,l)$, the affine term depends on $S$ alone, $\beta_j=-\frac1N\sum_{k,l}S_{kl}f_{jkl}$. A real symmetric Kossakowski matrix, $S=0$, is a common simplification, but it forces $\bvec=0$, and so excludes every non-unital process, amplitude damping among them; we therefore keep $\gamma$ Hermitian. A Hermitian matrix is positive semidefinite if and only if the real symmetric matrix
\begin{equation}\label{eq:realembedding}
    \begin{pmatrix} R & -S \\ S & R\end{pmatrix}\succeq 0
\end{equation}
of twice the order is. For a qubit this is a linear matrix inequality of order six in the nine real numbers of $R$ and $S$, and the map $(\thvec,R,S)\mapsto(\Amat,\bvec)$ is a bijection of $\mathbb R^{12}$. In the examples with a qubit we use the Bloch vector $\vec r=\sqrt2\,\xvec$, $r_j=\Tr(\sigma_j\rho)$, which obeys $\dot{\vec r}=\Amat\vec r+\sqrt2\,\bvec$. A qubit that relaxes towards $\ket0$ at the rate $\gamma_1=1/T_1$ and dephases at the rate $\gamma_\phi$ has the transverse rate
\begin{equation}\label{eq:T1T2}
    \frac1{T_2}=\frac1{2T_1}+\gamma_\phi,\qquad\text{so that}\qquad T_2\le2T_1,
\end{equation}
and its Kossakowski matrix has the eigenvalues $\gamma_1$, $0$ and $\gamma_\phi$.

The system is observed, as in state tomography, at discrete times. For samples at the interval $\Delta t$ the autonomous system obeys
\begin{equation}\label{eq:discrete}
\xvec_{j+1} = \mathbf{G}\,\xvec_j + \vec g,\qquad \mathbf G=\ee^{\Amat\Delta t},\quad \vec g=\int_0^{\Delta t}\ee^{\Amat s}\bvec\,ds,
\end{equation}
and with controls held constant over each interval the extended vector $(\xvec,1)$ is propagated by $\mathbf G_j=\exp[(\Amat+\sum_k\Nmat_ku_k(j\Delta t))\Delta t]$, with $\Amat$ extended as above. We use these forms when the data are snapshots of the state (Secs.~\ref{sec:timeseries} and~\ref{sec:pipeline}).

\subsection{Semidefinite programming}\label{sec:sdp}

Beyond the simplest settings, recovering $(\thvec,\gamma)$ from data leads to nonconvex polynomial optimisation problems, for which local solvers give no guarantee of global optimality. We replace such problems by a hierarchy of convex relaxations, each of which is a semidefinite programme (SDP). Semidefinite programming underlies everything that follows: deciding whether a polynomial is a sum of squares is an SDP (Sec.~\ref{sec:sos}), the duality of SDPs supplies the lower bounds reported in Secs.~\ref{sec:single}--\ref{sec:sparsity}, and the cost of large SDPs is what motivates the sparsity of Sec.~\ref{sec:sparsitybackground}. When the entries of $\gamma$ are themselves the unknowns, or depend affinely on them, the constraint $\gamma\succeq0$ is a linear matrix inequality (LMI), and the convex problem is already an SDP; when $\gamma$ depends polynomially on fewer parameters it becomes a PMI (Sec.~\ref{sec:pmi}). In the standard primal form an SDP reads
\begin{equation}\label{eq:sdp}
\begin{aligned}
p^\star=\min_{X\in\mathbb{S}^m}\ & \langle C,X\rangle\\
\text{s.t.}\ & \langle B_i,X\rangle=b_i,\quad i=1,\dots,q,\\
& X\succeq 0,
\end{aligned}
\end{equation}
where $\mathbb{S}^m$ denotes the real symmetric matrices of order $m$ and $\langle C,X\rangle=\Tr(CX)$. Its dual is
\begin{equation}\label{eq:sdpdual}
d^\star=\max_{y\in\mathbb{R}^q}\ b^\top y\quad\text{s.t.}\quad C-\sum_{i=1}^q y_iB_i\succeq 0 .
\end{equation}
For any feasible $X$ and $y$ we have $\langle C,X\rangle-b^\top y=\langle C-\sum_iy_iB_i,X\rangle\ge0$, the inner product of two positive semidefinite matrices being nonnegative. Every feasible point of the dual therefore bounds $p^\star$ from below, and it is this weak duality that makes the bounds below certificates; under strict feasibility the two optimal values coincide. Interior-point methods solve~\eqref{eq:sdp} to high accuracy in few iterations, but each iteration forms and factorises a dense matrix of order $q$, so that their cost and memory grow quickly with the size of the relaxation. First-order splitting methods, such as the solver SCS~\cite{odonoghue2016conic} that we use, reach larger problems at a lower accuracy. A numerical solution is accurate only to the tolerance of the solver, and a bound is certified only to that tolerance (Sec.~\ref{sec:solving}).

\subsection{Polynomial optimisation and the moment--SOS hierarchy}\label{sec:sos}

Consider the polynomial optimisation problem
\begin{equation}\label{eq:pop}
    f^{*} = \inf_{x\in\mathbb{R}^n} f(x)\quad\text{s.t.}\quad g_{i}(x)  \geq 0, \quad i =1,\dots,q,
\end{equation}
where $f$ and the $g_i$ are real polynomials, and let $\mathcal{K} = \{ x : g_i(x) \geq 0,\ i = 1, \dots, q\}$ be its feasible set. The problem is not convex in general. Its value is the largest $\lambda$ for which $f-\lambda$ is nonnegative on $\mathcal K$. Nonnegativity is hard to decide, but a sufficient condition is membership of the quadratic module
\begin{equation}
    \mathcal{Q}(g)=\Big\{\sigma_{0} + \sum_{i=1}^{q} \sigma_{i}g_{i}\ :\ \sigma_0,\dots,\sigma_q\in\Sigma[x]\Big\},
\end{equation}
where $\Sigma[x]$ denotes the sums of squares of polynomials. A polynomial $\sigma$ of degree $2d$ is a sum of squares if and only if $\sigma(x)=m_d(x)^\top Q\,m_d(x)$ for some $Q\succeq0$, where $m_d(x)$ is the vector of the $\binom{n+d}{d}$ monomials of degree at most $d$, and to decide this is an SDP. If $\mathcal Q(g)$ contains $r^2-\norm{x}^2$ for some $r$, which is the Archimedean condition and can always be arranged by adding a ball constraint to a bounded problem, Putinar's Positivstellensatz~\cite{putinar1993positive} asserts that every polynomial strictly positive on $\mathcal K$ belongs to $\mathcal Q(g)$. Bounding the degrees gives the SOS side of the hierarchy of Lasserre~\cite{lasserre2001global},
\begin{equation}\label{eq:sosrelax}
\begin{aligned}
    \lambda^{(d)}=\sup_{\lambda,\sigma_i}\ & \lambda\\
    \text{s.t.}\ & f-\lambda=\sigma_0+\sum_{i=1}^q\sigma_ig_i,\\
    & \deg\sigma_0,\ \deg(\sigma_ig_i)\le2d .
\end{aligned}
\end{equation}
Each $\lambda^{(d)}$ is a lower bound on $f^*$, the sequence does not decrease with the order $d$, and under the Archimedean condition it converges to $f^*$.

The dual of~\eqref{eq:sosrelax} is a relaxation over moments. For a probability measure $\mu$ on $\mathcal K$ let $y_{\alpha} = \int x^{\alpha}d\mu$, where $\alpha \in \mathbb{N}^n$ is a multi-index and $x^{\alpha}=x_{1}^{\alpha_1}\cdots x_{n}^{\alpha_n}$, and let $L_y(f)=\sum_\alpha f_\alpha y_\alpha$ be the linear functional that replaces each monomial of $f$ by its moment. The moment matrix $[M_{d}(y)]_{\alpha\beta} = y_{\alpha +\beta}$, $|\alpha|,|\beta|\le d$, satisfies $p^\top M_d(y)p=L_y(p^2)\ge0$ for every polynomial $p$ of degree $d$ with coefficient vector $p$, and is therefore positive semidefinite; so are the localising matrices $[M_{d-d_i}(g_iy)]_{\alpha\beta}=\sum_{\eta}g_{i,\eta}y_{\alpha+\beta+\eta}$, $|\alpha|,|\beta|\le d-d_i$, $d_{i} =\lceil \deg g_{i}/2 \rceil$, since $g_i\ge0$ on $\mathcal K$. Keeping only these conditions gives the SDP
\begin{equation}\label{eq:momrelax}
    \begin{aligned}
        f^{(d)} = \inf_{y}\ & L_{y}(f) \\
        \text{s.t.}\ & y_{0} = 1,\quad M_{d}(y) \succeq 0,\\
        & M_{d-d_{i}}(g_{i}y) \succeq 0,\quad i=1,\dots,q,
    \end{aligned}
\end{equation}
whose constraints are LMIs in $y$. The moments of every probability measure on $\mathcal K$ are feasible, whence $f^{(d)}\le f^*$, and by weak duality $\lambda^{(d)}\le f^{(d)}$. If at the optimum $\operatorname{rank}M_d(y)=\operatorname{rank}M_{d-d_{\mathcal K}}(y)$, with $d_{\mathcal K}=\max_i d_i$, the moment matrix is said to be flat. The relaxation is then exact, $y$ is the moment sequence of a measure supported on $r=\operatorname{rank}M_d(y)$ global minimisers, and these atoms can be read off the moment matrix by linear algebra~\cite{curto2005truncatedkmomentproblemsvariables, henrion2005detecting}, a procedure that is robust to small errors in the moments~\cite{Klep2018}. When the minimiser is unique and the relaxation exact, it is the vector of first-order moments $(y_{e_1},\dots,y_{e_n})$, which we call the pseudo-moment estimate of the minimiser. The monographs~\cite{lasserre_2015, Henrion2020} treat the hierarchy at length.

\subsection{Polynomial matrix inequalities}\label{sec:pmi}

A problem with a polynomial matrix inequality has the form
\begin{equation}\label{eq:pmiproblem}
    f^{*} = \inf_{x} f(x) \quad\text{s.t.}\quad G(x) \succeq 0,
\end{equation}
where $G(x)\in\mathbb{S}^{m}$ is a symmetric matrix whose entries are polynomials in $x$. If $G$ is affine in $x$, the constraint is an LMI and its feasible set a spectrahedron, and if $f$ is moreover convex and quadratic, \eqref{eq:pmiproblem} is a convex problem which an SDP solves directly. In general it is not convex. The PMI may be replaced by scalar polynomial inequalities, for instance by requiring the principal minors of $G(x)$ to be nonnegative, as in~\cite{Popovych2024}, but there are $2^m-1$ of them, of degree up to $m\deg G$. The matrix hierarchy avoids this. A polynomial matrix $S(x)$ is called an SOS matrix if $S(x) = H(x)^{\top}H(x)$ for some polynomial matrix $H(x)$, or equivalently if $S(x)=(I_m\otimes m_d(x))^\top Q\,(I_m\otimes m_d(x))$ for some $Q\succeq0$, which is again an SDP. Scherer and Hol~\cite{scherer2006matrix} proved the matrix analogue of Putinar's theorem: under a matrix form of the Archimedean condition, every polynomial strictly positive on $\{x:G(x)\succeq0\}$ is of the form $\sigma_0(x)+\langle S(x),G(x)\rangle$, with $\sigma_0$ a sum of squares and $S$ an SOS matrix. Bounding the degrees gives a hierarchy of SDPs with the properties described above. On the side of the moments the localising matrix of a scalar constraint is replaced by
\begin{equation}\label{eq:matrixlocalizing}
    M_{d-d_G}(Gy)=L_y\Big(G(x)\otimes m_{d-d_G}(x)\,m_{d-d_G}(x)^\top\Big)\succeq0,
\end{equation}
with $d_G=\lceil\deg G/2\rceil$ and $L_y$ applied entrywise, a block matrix of order $m\binom{n+d-d_G}{d-d_G}$, and the values of the relaxations converge to $f^*$ under the same condition~\cite{henrion2006convergent}. Scalar and matrix constraints may be combined. The Kossakowski matrix is Hermitian, and we impose its positivity through the real form~\eqref{eq:realembedding}, so that a Hermitian PMI of order $m$ becomes a real one of order $2m$.

\subsection{Sparsity}\label{sec:sparsitybackground}

The order $\binom{n+d}{d}$ of the moment matrix grows quickly with the number of variables and with the order of the relaxation, and the localising matrix~\eqref{eq:matrixlocalizing} of a PMI is $m$ times larger again. The large instances that arise in practice are usually sparse, and four kinds of structure reduce their relaxations.

\emph{Chordal sparsity of the matrix.} The pattern of nonzero entries of a symmetric matrix defines a graph on its rows, which is called chordal if every cycle of length four or more has a chord. A matrix with a chordal pattern is positive semidefinite if and only if it is a sum of positive semidefinite matrices each supported on one maximal clique of the graph~\cite{AGLER1988101}; dually, a partial matrix specified on the cliques has a positive semidefinite completion if and only if every clique block is positive semidefinite~\cite{grone1984positive}; see~\cite{vandenberghe2015chordal}. Zheng and Fantuzzi~\cite{Zheng2023} carried these results over to polynomial matrices. A PMI with a chordal pattern has SOS certificates that split over the cliques, so that blocks of order $|\mathcal C_k|\binom{n+d}{d}$, one for each clique $\mathcal C_k$, take the place of one block of order $m\binom{n+d}{d}$.

\emph{Correlative sparsity.} If the variables can be grouped into cliques such that each constraint involves the variables of one clique only, and the objective is a sum of terms each of which does, the moment and SOS matrices may be restricted to the cliques~\cite{waki2006sums}; when the cliques have the running intersection property, the sparse hierarchy still converges~\cite{lasserre2006convergent}.

\emph{Term sparsity.} Even when all the variables interact, few monomials may occur. TSSOS~\cite{TSSOS} restricts the Gram matrices to blocks found by an iterative closure of the support, and Miller, Wang and Guo~\cite{miller2024sparse} extended the method to PMIs.

\emph{State lifting.} When a polynomial is computed through a chain of maps of low dimension, $s_k=F(s_{k-1},x_k)$, as is the state of a system evolved over many steps, the intermediate states may be lifted to new variables tied by these equalities, which makes the problem correlatively sparse along the chain~\cite{balada2025global, balada2026composition}.

None of these reductions comes for nothing. A sparse relaxation is in general weaker than the dense one of the same order, its convergence requires conditions such as the running intersection property, and minimisers can be extracted only if the moment matrices are flat on each clique and consistent on the overlaps~\cite{magron2023sparse}.

\section{Identification with a polynomial matrix inequality}\label{sec:formulation}

\subsection{The physical generator nearest to an estimate}\label{sec:distance}

Suppose that the system matrix and the affine term have been estimated as $(\hat\Amat,\hat\bvec)$, for instance by fitting the one-step propagator to tomographic snapshots and taking its logarithm (Sec.~\ref{sec:pipeline}), or by a realisation algorithm~\cite{Zhang2015}. By~\eqref{eq:Abeta} both are linear in the unknowns,
\begin{equation}\label{eq:map}
\begin{aligned}
\Amat(\thvec,\gamma)&=\sum_p\theta_p\Amat^{H}_p+\sum_{l,m}\gamma_{lm}\Amat^{D}_{lm},\\
\bvec(\gamma)&=\sum_{l,m}\gamma_{lm}\vec b_{lm},
\end{aligned}
\end{equation}
where the matrices $\Amat^H_p$ and $\Amat^D_{lm}$ and the vectors $\vec b_{lm}$ are fixed by the structure constants of the basis. We consider
\begin{equation}\label{eq:distance}
\begin{aligned}
\varrho(\hat\Amat,\hat\bvec)=\min_{\thvec,\gamma}\ & \norm{\Amat(\thvec,\gamma)-\hat\Amat}_F^2+\norm{\bvec(\gamma)-\hat\bvec}^2\\
\text{s.t.}\ & \gamma\succeq0,
\end{aligned}
\end{equation}
the squared Frobenius distance from the estimate to the set of GKSL generators. This set is the image of $\mathbb R^{n}$ times the cone of positive semidefinite matrices under a linear map, and is therefore a convex cone, which we shall call the GKSL cone. The objective is a convex quadratic and the constraint, through~\eqref{eq:realembedding}, an LMI, so that the relaxation of order one is exact. For a qubit we measure the distance in the normalisation of the Bloch vector, with $\sqrt2\,\bvec$ in place of $\bvec$.

The value of~\eqref{eq:distance} is a certificate either way. If it is positive, no Hamiltonian and no positive semidefinite Kossakowski matrix reproduce the estimate. If it vanishes, the minimiser, read off the pseudo-moments, is a GKSL generator that does, and it is the only one, since the map~\eqref{eq:map} is injective by the uniqueness of the canonical form~\eqref{eq:gks}; the reconstruction formulae are given in~\cite{Parvaiz2025}. Problem~\eqref{eq:distance} does not by itself identify a system from data. It is the second stage of a two-stage estimator, whose first stage is any consistent estimator of $(\Amat,\bvec)$, and it adds what the first stage lacks, namely physicality, with a certificate. Since state tomography observes the coherence vector in its physical coordinates, the data determine $(\Amat,\bvec)$ uniquely, and not merely up to a similarity transformation, as a realisation from partial observations would; with partial observations one would instead fit the input--output behaviour that the data determine, which is a polynomial of higher degree in the unknowns.

When the data are fewer than the unknowns, as in Secs.~\ref{sec:consistent} and~\ref{sec:levels}, the same problem is posed with the data map in place of the identity: one minimises $\norm{\Phi p-y}^2$ subject to $\gamma\succeq0$, where $p=(\thvec,R,S)$ collects the parameters and $\Phi$ maps them to the measured quantities $y$.

\subsection{Fitting time series}\label{sec:timeseries}

When the data are snapshots $\xvec^{(l)}_j=\xvec^{(l)}(t_j)$ of trajectories from $n+1$ affinely independent initial states, one may instead fit the generator to them directly, which avoids the matrix logarithm and the choice of its branch. The natural objective is the one-step prediction error
\begin{equation}\label{eq:loss_function_controlled_oqs}
    L\left(\thvec,\gamma\right) = \sum_{l}\sum_{j} \Big\|\vec{x}^{(l)}_{j+1} -\mathbf G_j(\thvec,\gamma)\,\vec{x}^{(l)}_{j}\Big\|^{2},
\end{equation}
with the propagators of Sec.~\ref{sec:oqs} acting on the extended vectors; the autonomous case is $u=0$. The objective is not polynomial, and two polynomial approximations have been used. Simpson's rule on the integrated equation over two steps~\cite{Popovych2024} gives, for equally spaced samples,
\begin{equation}\label{eq:loss_function_simpson_rule_BDS}
\begin{aligned}
L^{\mathrm{S}}(\thvec, \gamma) = \sum_{l}\sum_{j\ge3} \Big\| &\vec{x}^{(l)}_{j} - \vec{x}^{(l)}_{j-2}
-\frac{\Delta t}{3} \Big[ \mathbf B_{j-2}\vec{x}^{(l)}_{j-2} \\
&+ 4\mathbf B_{j-1}\vec{x}^{(l)}_{j-1} + \mathbf B_{j}\vec{x}^{(l)}_{j}\Big]\Big\|^2,
\end{aligned}
\end{equation}
with $\mathbf B_j\vec x=\Amat\vec x+\bvec+\sum_k u_k(t_j)\Nmat_k\vec x$, and a local error of order $\Delta t^5$. It is quadratic in $(\thvec,\gamma)$, so that the fit subject to $\gamma\succeq0$ is again a convex problem with an LMI. Alternatively the exponential may be expanded. For any square matrix $X$ and real $\alpha$ the Jacobi--Anger expansion gives
\begin{equation}\label{eq:chebyshev}
\begin{aligned}
\ee^{\alpha X}&=J_0(\alpha)I+2\sum_{k\ge1}J_k(\alpha)\,T_k,\\
T_0&=I,\quad T_1=X,\quad T_{k+1}=2XT_k+T_{k-1},
\end{aligned}
\end{equation}
with $J_k$ the Bessel functions of the first kind. The truncation after $p$ terms converges fastest when the spectrum of $X$ lies on the segment $\imath[-1,1]$, as it does for an anti-Hermitian $X$ of norm at most one; the spectra of dissipative generators lie off this segment and need more terms. With $X$ proportional to the generator, the truncation turns~\eqref{eq:loss_function_controlled_oqs} into a polynomial of degree $2p$ in $(\thvec,\gamma)$, which is not convex for $p\ge2$. Since the number of unknowns grows as $N^4$, the degree must be kept low, and for more than a few levels the objective of Simpson's rule is to be preferred. Both objectives, like every criterion that uses noisy samples as regressors, are biased by the noise in the regressors (Sec.~\ref{sec:pipeline}).

\subsection{Where the matrix inequality is polynomial}\label{sec:where}

Problem~\eqref{eq:distance} and the fit by Simpson's rule are convex, and the relaxation of order one solves them exactly; the hierarchy proper is needed only where the objective or the matrix inequality is of higher degree. Table~\ref{tab:examples} lists the examples of this paper, which are of three kinds. Table~\ref{tab:complexity} classifies them by convexity and complexity, with proofs in Appendix~\ref{app:complexity}. The first are convex problems with LMIs, solved exactly at order one, which nevertheless answer questions that are not usually put to a solver: whether an estimate is physical, how large a confidence region or a set of consistent generators is, how many preparations a model requires, and how far recorded dynamics lie from a class of dynamics. The second are nonconvex polynomial objectives under scalar constraints, where the hierarchy certifies the global minimum and finds all the minimisers. The third is a genuine PMI, whose entries are polynomials of degree seven in a parameter. Genuinely polynomial matrix inequalities arise also when the Kossakowski matrix is parametrised by a few physical rates through products of them, as when the coefficients $c_{jl}$ of the jump operators are themselves unknown and $\gamma=\sum_lc_lc_l^\dagger$, and in the controlled case, where the propagators enter the objective.

\begin{table*}[t]
\caption{The examples of this paper, in the order of Table~\ref{tab:complexity}. ``Unknowns'' counts the real decision variables, and ``Degree'' is that of the objective; ``exact'' means that the bound equals the global minimum, either because the problem is convex or because the moment matrix is flat, and ``bracket'' that the bound and a local solution agree to the stated tolerance.}
\label{tab:examples}
\begin{ruledtabular}
\begin{tabular}{p{3.7cm}p{0.9cm}p{1.9cm}p{1.0cm}p{3.4cm}p{0.9cm}p{2.6cm}}
\R Problem & \R Fig. & \R Unknowns & \R Degree & \R Constraints & \R Order & \R Outcome \tabularnewline
\hline
\R Order of a model: Markovian qubit & \R 9 & \R 2 & \R 2 & \R LMI of order 2 & \R 1 & \R exact (convex) \tabularnewline
\R Distance to the GKSL cone & \R 1, 2, 3 & \R 12 & \R 2 & \R LMI of order 6 & \R 1 & \R exact (convex) \tabularnewline
\R Recovery of an $N$-level generator from $K$ preparations & \R 7 & \R $N^2(N^2-1)$, up to 1260 & \R 2 & \R LMI of order $2(N^2-1)$, up to 70 & \R 1 & \R exact (convex) \tabularnewline
\R Support function of a confidence region & \R 4 & \R 12 & \R 1 & \R LMI of order 6, one convex quadratic & \R 1 & \R exact (convex) \tabularnewline
\R Widths of the consistent set & \R 6 & \R 12 & \R 1 & \R linear, with or without an LMI of order 6 & \R 1 & \R exact (convex) \tabularnewline
\R Distances to the classes of dynamics & \R 10 & \R 12 per step & \R 2 & \R LMIs of order 6, 6, 4 & \R 1 & \R exact (convex) \tabularnewline
\R Physicality at every bias & \R 11 & \R 1, and $x\in[-1,1]$ & \R 1 & \R PMI of order $n$, degree 7 in $x$ & \R 4 & \R exact (bound equals the minimum) \tabularnewline
\R Order of a model: qubit with a hidden mode & \R 9 & \R 2 & \R 6 & \R linear (a triangle) & \R 3 & \R bracket, $10^{-8}$ \tabularnewline
\R Aliases of one mode & \R 8 & \R 2 & \R 8, 10 & \R the unit disc & \R 4, 5 & \R exact (flat; 4, 5, 1 atoms) \tabularnewline
\end{tabular}
\end{ruledtabular}
\end{table*}

\begin{table*}[t]
\caption{The examples of Table~\ref{tab:examples}, classified and ordered by complexity (convex, then convex but semi-infinite, then nonconvex) and, within a class, by size. Sizes are given for $N$ levels; ``blocks'' are the positive semidefinite blocks of the SDP that is solved, and $T$ is the number of steps. ``$\varepsilon$-poly'' means solvable to accuracy $\varepsilon$ in time polynomial in the size and $\log(1/\varepsilon)$. No example is convex and unconstrained.}
\label{tab:complexity}
\begin{ruledtabular}
\begin{tabular}{p{3.1cm}p{2.5cm}p{3.3cm}p{5.6cm}l}
 & & \multicolumn{2}{c}{Complexity} & \tabularnewline
\cline{3-4}
\R Problem & \R Class & \R Class & \R Size, for $N$ levels & Proof \tabularnewline
\hline
\R Order of a model: Markovian qubit & \R convex, constrained (LMI of order 2) & \R $\varepsilon$-poly & \R 2 unknowns, one block of order 2; $N=2$ only & Prop.~\ref{prop:cvx} \tabularnewline
\R Distance to the GKSL cone & \R convex, constrained (SDP) & \R $\varepsilon$-poly & \R $N^2(N^2-1)$ unknowns, one block of order $2(N^2-1)$ & Prop.~\ref{prop:cvx} \tabularnewline
\R Recovery of an $N$-level generator from $K$ preparations & \R convex, constrained (SDP) & \R $\varepsilon$-poly & \R as above, with $K(N^2-1)$ residuals & Prop.~\ref{prop:cvx} \tabularnewline
\R Support function of a confidence region & \R convex, constrained (SDP and a ball) & \R $\varepsilon$-poly & \R as above, and one second-order cone of dimension $N^2(N^2-1)+1$; one SDP per direction & Prop.~\ref{prop:cvx} \tabularnewline
\R Widths of the consistent set & \R convex, constrained (LP, or SDP) & \R in P (LP); $\varepsilon$-poly (SDP) & \R as above, with $2N^2(N^2-1)$ solves & Prop.~\ref{prop:cvx} \tabularnewline
\R Distances to the classes of dynamics & \R convex, constrained (SDP) & \R $\varepsilon$-poly; P-divisible: $N=2$ only, NP-hard for $N\ge3$ & \R semigroup: as above; CP-divisible: $T$ such problems; P-divisible: 13 unknowns and a block of order 4 per step & Prop.~\ref{prop:cvx} \tabularnewline
\R Physicality at every bias & \R convex in $t$, constrained, semi-infinite in $x$ & \R $\varepsilon$-poly, exact at order 4; NP-hard for a multivariate bias & \R $\log_2 N$ qubits: dense, one block of order $5\log_2 N$; chordal, $\log_2 N-1$ blocks of order 10 & Prop.~\ref{prop:bias} \tabularnewline
\R Order of a model: qubit with a hidden mode & \R nonconvex & \R NP-hard for many unknowns, $d\ge2$; polynomial for a fixed number & \R 2 unknowns, moment block of order 10, three localising blocks of order 6; $N=2$ only & Prop.~\ref{prop:ncvx} \tabularnewline
\R Aliases of one mode & \R nonconvex & \R NP-hard for many unknowns, $d\ge4$; polynomial for a fixed number & \R 2 unknowns per mode, moment blocks of order 15, 21 and localising blocks of order 10, 15; at most $N^2-1$ modes & Prop.~\ref{prop:ncvx} \tabularnewline
\end{tabular}
\end{ruledtabular}
\end{table*}

\subsection{Solving and checking}\label{sec:solving}

All the relaxations were built with \texttt{pysparsepmi}~\cite{pysparsepmi} and solved with SCS~\cite{odonoghue2016conic}, at tolerances of $10^{-8}$ to $10^{-10}$. A bound was accepted only when SCS reported the status \emph{optimal}, and every bound was checked against an independent computation: a direct solution of the convex problems with CVXPY, a local solution of the nonconvex ones, closed forms where these exist, and, for the minimisers, the value of the objective at the points read off the pseudo-moments. For the convex problems of Sec.~\ref{sec:levels}, with up to $1260$ unknowns, the relaxation of order one coincides with the problem itself, and the sweeps solve it directly with CVXPY; on the instances with two and three levels on which we compared them, the certificates of \texttt{pysparsepmi} agree with these solutions to $10^{-9}$. In floating point a bound is certified only to the tolerance of the solver, and a rigorous certificate would require an a posteriori validation of the SOS decomposition. A solve reported as inaccurate may return a value on the wrong side of the optimum, and is then no bound at all.

\section{The physicality of a qubit}\label{sec:single}

\subsection{The boundary of the GKSL cone}\label{sec:boundary}

We begin with the damped qubit of Appendix~\ref{app:models}, which precesses at the frequency $\omega=3$, relaxes towards $\ket0$ at the rate $\gamma_1=0.2$ and dephases at the rate $\gamma_\phi=0.4$. By~\eqref{eq:T1T2} its Kossakowski matrix $\gamma_0$ has the eigenvalues $0$, $0.2$ and $0.4$. The zero is not an accident: a qubit that relaxes but does not heat has a singular Kossakowski matrix, and its generator lies on the boundary of the GKSL cone. To cross that boundary we move the spectrum rigidly,
\begin{equation}\label{eq:shift}
  \gamma(\varepsilon) = \gamma_0 + \varepsilon I,
  \qquad \lambda_{\min}\bigl(\gamma(\varepsilon)\bigr)=\varepsilon,
\end{equation}
which adds isotropic depolarisation at the rate $2\varepsilon$ to the Bloch equations and leaves the Hamiltonian and the affine term alone. For $\varepsilon<0$ the generator would carry the Bloch vector to $(0,0,0.2/(0.2+2\varepsilon))$, a point outside the ball, and no completely positive dynamics does that.

\begin{figure*}[t]
  \centering
  \includegraphics[width=\textwidth]{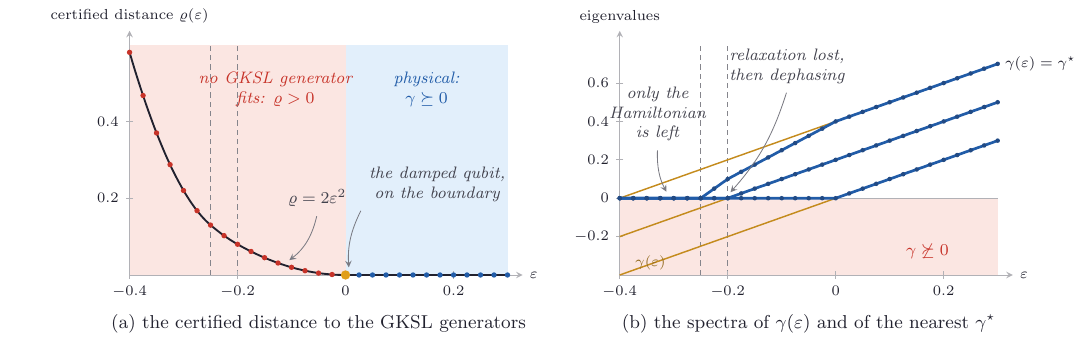}
  \caption{The boundary of the GKSL cone, crossed along a line. The Kossakowski matrix $\gamma_0$ of the damped qubit, with the eigenvalues $0$, $0.2$ and $0.4$, is shifted to $\gamma(\varepsilon)=\gamma_0+\varepsilon I$, whose least eigenvalue is $\varepsilon$, with the Hamiltonian held fixed. (a) The squared distance $\varrho(\varepsilon)$ from the generator to the GKSL cone, certified by \texttt{pysparsepmi} at order one (dots: red where positive, blue where zero) and solved directly with CVXPY (line). It vanishes for $\varepsilon\ge0$ and equals $2\varepsilon^2$ down to $\varepsilon=-0.2$; the dashed lines mark the changes of regime at $-0.2$ and $-0.25$. (b) The eigenvalues of $\gamma(\varepsilon)$ (gold) and of the Kossakowski matrix $\gamma^\star$ of the nearest GKSL generator (blue; the dots are read off the pseudo-moments). For $\varepsilon<0$ the nearest generator lies on the boundary: it first loses part of its relaxation, at $\varepsilon=-0.2$ all of it, and at $\varepsilon=-0.25$ its dephasing as well, after which only the Hamiltonian is left.}
  \label{fig:sweep}
\end{figure*}

Figure~\ref{fig:sweep} shows the certified distance~\eqref{eq:distance} and the nearest GKSL generator along the line. For $\varepsilon\ge0$ the distance vanishes, as it must. For $\varepsilon<0$ it is positive, and the nearest physical generator gives up its rates one at a time. Down to $\varepsilon=-0.2$ it is a qubit of the form~\eqref{eq:T1T2} with the weaker relaxation $\gamma_1=0.2+\varepsilon$, and $\varrho=2\varepsilon^2$; between $-0.2$ and $-0.25$ it dephases only; and below $-0.25$ nothing is left of it but the Hamiltonian. Each of the $29$ certificates of the figure agrees with a direct solution, and with the closed form of the stretch on which it lies, to $10^{-8}$. A strictly positive certified bound is an impossibility certificate. It proves that no Hamiltonian and no positive semidefinite Kossakowski matrix reproduce the dynamics, which is more than the failure of a solver to find a good fit would tell us.

\begin{figure*}[t]
  \centering
  \includegraphics[width=\textwidth]{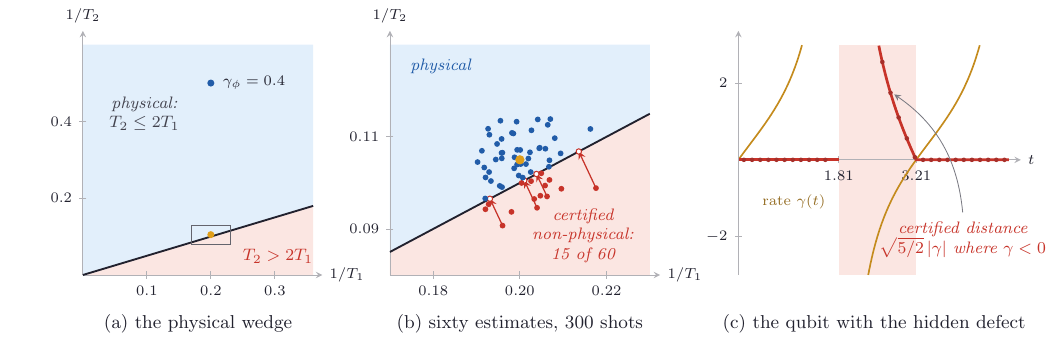}
  \caption{Certified physicality of an estimated qubit generator. The squared distance~\eqref{eq:distance} from an estimate to the nearest GKSL generator is bounded from below by an SOS certificate for the PMI $\gamma\succeq0$; the problem is convex, the bound exact, and a direct solution agrees with it. (a) The generators of a qubit that relaxes towards $\ket0$ at the rate $1/T_1$ and loses coherence at the rate $1/T_2$: the physical ones fill the wedge $T_2\le2T_1$ (blue), and the certificate is positive below it. Marked are the damped qubit, with the pure dephasing rate $\gamma_\phi=0.4$, far inside, and a relaxation-limited qubit with $\gamma_\phi=0.005$, near the edge (gold). (b) Sixty estimates of $(1/T_1,1/T_2)$ for the latter, each fitted to simulated relaxation and dephasing experiments with $8$ times and $300$ shots at each time. Fifteen of them have $T_2>2T_1$ and are certified non-physical (red); the arrows join four of them to their nearest physical generators, which lie on the edge of the wedge. (c) The qubit with a hidden defect, whose time-local generator is amplitude damping at the rate $\gamma(t)$ (gold). The certified distance (red; the dots are individual certificates) vanishes while $\gamma\ge0$, and equals $\sqrt{5/2}\,\abs{\gamma}$ while $\gamma<0$, between $t=1.81$ and $3.21$, where the nearest GKSL generator is zero.}
  \label{fig:physicality}
\end{figure*}

The shift moves $\gamma$ along a line. Figure~\ref{fig:physicality} shows a slice of the twelve-dimensional set of qubit generators that is familiar from the laboratory. A qubit that relaxes towards $\ket0$ at the rate $1/T_1$ and loses coherence at the rate $1/T_2$ has, in the rotating frame and for the Bloch vector, $\Amat=-\mathrm{diag}(1/T_2,1/T_2,1/T_1)$ and $\sqrt2\,\bvec=(0,0,1/T_1)$, and by~\eqref{eq:T1T2} it is physical if and only if $T_2\le2T_1$. The familiar inequality is thus a slice of the spectrahedron of GKSL generators, and the certificate~\eqref{eq:distance} vanishes on one side of it and is positive on the other (Fig.~\ref{fig:physicality}a). A qubit limited by relaxation lies close to the edge of this wedge. For such a qubit, with $1/T_1=0.2$ and a pure dephasing rate of $0.005$, we simulated sixty pairs of experiments: a $T_1$ experiment, preparing $\ket1$ and measuring its population at $8$ times in $[1,15]$, and a $T_2$ experiment, preparing $\ket+$ and measuring $\langle\sigma_x\rangle$ at $8$ times in $[1,20]$, with $300$ shots at each time. Of the sixty least-squares estimates of $(1/T_1,1/T_2)$ fifteen, a quarter, have $T_2>2T_1$ and are certified non-physical (Fig.~\ref{fig:physicality}b). For such an estimate the nearest physical generator lies on the edge of the wedge, at $1/T_1^\star=(2/\hat T_2+4/\hat T_1)/5$ and $T_2^\star=2T_1^\star$, and every certified value agrees with this closed form and with a direct solution to $10^{-8}$.

The certificate may equally be applied, instant by instant, to a time-local generator. A qubit that exchanges its excitation with a hidden two-level defect, itself damped (Appendix~\ref{app:models}), has reduced dynamics that is amplitude damping with the amplitude $c(t)$ and the time-local rate $\gamma(t)=-2\,\frac{d}{dt}\ln\abs{c(t)}$, so that $\Amat=-\mathrm{diag}(\gamma/2,\gamma/2,\gamma)$ and $\sqrt2\,\bvec=(0,0,\gamma)$. The rate is negative between $t=1.81$ and $t=3.21$, while the excitation returns from the defect. There the certified distance to the GKSL cone is $\sqrt{5/2}\,\abs{\gamma(t)}$, attained at the zero generator, and elsewhere it vanishes (Fig.~\ref{fig:physicality}c). No Markovian model of the qubit alone reproduces its dynamics in that interval, and the certificate says so at each instant.

\subsection{Noise and confidence regions}\label{sec:noise}

\begin{figure*}[t]
  \centering
  \includegraphics[width=\textwidth]{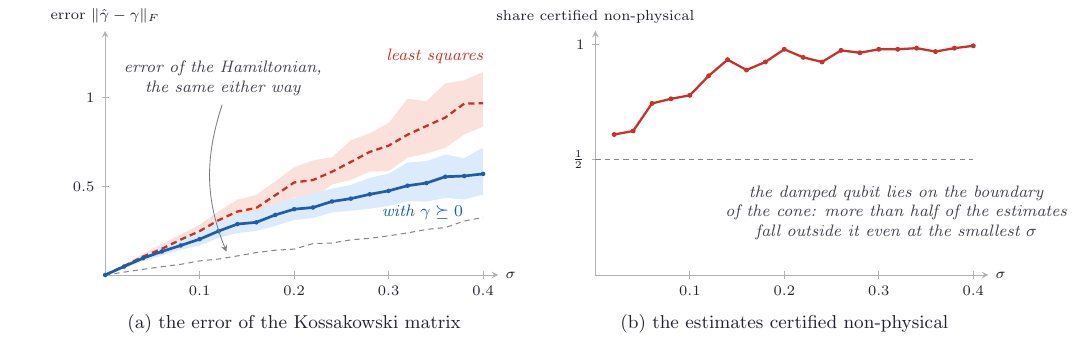}
  \caption{Recovery of a noisy generator of the damped qubit, with and without positivity. Each of the twelve entries of $(\Amat,\bvec)$ is estimated with an independent Gaussian error of standard deviation $\sigma$, and $(\thvec,\gamma)$ is recovered by least squares (red, dashed) or by least squares subject to $\gamma\succeq0$, certified by \texttt{pysparsepmi} (blue); $200$ data sets for each $\sigma$, and every certified value agrees with a direct solution. (a) The error $\norm{\hat\gamma-\gamma}_F$: medians, with the interquartile ranges washed. The constraint reduces the median error by a factor that falls from $0.95$ at $\sigma=0.02$ to $0.59$ at $\sigma=0.4$. The error of the Hamiltonian (grey, dashed) is the same either way. (b) The share of the raw estimates whose Kossakowski matrix has a negative eigenvalue, which is the share certified non-physical. Since the damped qubit lies on the boundary of the GKSL cone, it exceeds one half even for the smallest $\sigma$.}
  \label{fig:noise}
\end{figure*}

We now add noise. In Fig.~\ref{fig:noise} each of the twelve entries of the generator of the damped qubit is estimated with an independent Gaussian error of standard deviation $\sigma$, and the parameters are recovered by least squares, with and without the constraint $\gamma\succeq0$. Without it the recovery is the inverse of the bijection~\eqref{eq:map}; with it, it is the minimiser of~\eqref{eq:distance}, read off the pseudo-moments of the certificate. Two features stand out. The first is that, because the damped qubit lies on the boundary of the GKSL cone, more than half of the raw estimates are non-physical however small the noise, $61\%$ at $\sigma=0.02$, and nearly all of them from $\sigma=0.2$ on. The second is that positivity reduces the error of the Kossakowski matrix, by little when the noise is small and by more as it grows: the median error with the constraint is $0.95$ of that without it at $\sigma=0.02$, and $0.59$ at $\sigma=0.4$. The error of the Hamiltonian is unaffected, for the Hamiltonian columns of the map~\eqref{eq:map} are orthogonal to the dissipative ones, and positivity, which acts on $\gamma$ alone, cannot move it.

\begin{figure*}[t]
  \centering
  \includegraphics[width=\textwidth]{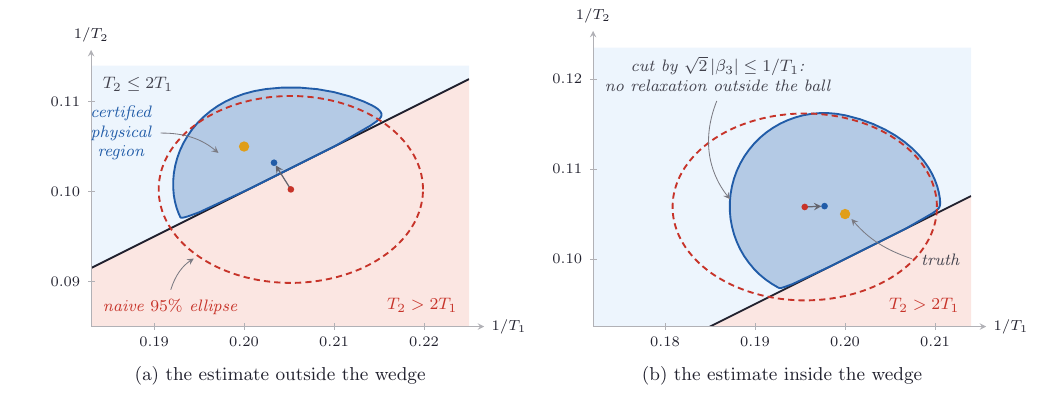}
  \caption{A confidence region that respects physics. The relaxation-limited qubit of Fig.~\ref{fig:physicality}, with all twelve entries of $(\Amat,\bvec)$ estimated with independent errors of standard deviation $0.006$. Dashed: the naive $95\%$ ellipse for $(1/T_1,1/T_2)$, which ignores physics. Blue: the shadow on this plane of the region~\eqref{eq:region}, the generators of GKSL form that fit the data as well as the best of them, up to the same allowance. Its boundary is the intersection of $72$ supporting half-planes, each certified by \texttt{pysparsepmi}, and of the half-plane $T_2\le2T_1$. Gold: the truth; red: the least-squares estimate; blue dot: the nearest generator of GKSL form. (a) An estimate outside the wedge: $62\%$ of the ellipse is unphysical, and the region has $0.38$ of its area. (b) An estimate inside the wedge: only $13\%$ of the ellipse is unphysical, yet the region has $0.65$ of its area, for it is cut on the left as well, by the face $\sqrt2\,\abs{\beta_3}\le-A_{33}$ of the GKSL generators, on which this qubit lies. Over $300$ data sets the ellipse contains the truth in $95.0\%$ of cases and the physical region in $96.7\%$.}
  \label{fig:region}
\end{figure*}

An estimate is of little use without an error bar, and the error bar usually given is an ellipse, the estimate with a multiple of its covariance about it. The ellipse knows nothing of physics. For the relaxation-limited qubit it reaches across the edge $T_2=2T_1$ of the wedge, and when the estimate itself lies outside the wedge, most of the ellipse does. A more honest region keeps only those physical generators that fit the data nearly as well as the best of them, that is to say the generators with $\gamma\succeq0$ whose misfit exceeds the certified least misfit $\varrho$ by no more than the allowance of the ellipse,
\begin{equation}\label{eq:region}
\mathcal C=\Big\{z=(\Amat,\bvec)\ \text{GKSL}:\ \norm{z-\hat z}^2\le\varrho(\hat z)+\sigma^2\chi^2_2(0.95)\Big\},
\end{equation}
where $\hat z$ collects the twelve entries of the estimate, each with an error of standard deviation $\sigma$, and $\chi^2_2(0.95)=5.99$. This is a spectrahedron cut by a ball, a convex set, and so is its shadow on the plane of the two rates. A convex set in the plane is the intersection of its supporting half-planes, and the support function in any one direction is again a problem with one matrix inequality, certified as before. In Fig.~\ref{fig:region} seventy-two directions suffice: the region they give and the polygon spanned by the maximisers differ by less than $2\%$ in area. When the estimate lies outside the wedge, the region keeps $0.38$ of the area of the ellipse. An estimate inside the wedge is more instructive, for its region is cut on the left as well. A qubit cannot relax to a point outside the Bloch ball, and so every GKSL generator has $\sqrt2\,\abs{\beta_3}\le-A_{33}$; a qubit that relaxes to $\ket0$ lies on this face, and the measured $\hat\beta_3$ then bounds $1/T_1$ from below. The plane of the two rates does not show the face, but the twelve-dimensional spectrahedron does. Nor is the smaller region bought at the price of coverage: over $300$ simulated data sets the ellipse contains the truth in $95.0\%$ of cases, and the physical region in $96.7\%$. Confidence regions confined to the physical states were proposed for state tomography by Christandl and Renner~\cite{christandl2012reliable} and by Faist and Renner~\cite{faist2016practical}; here the same idea is applied to generators, with the certificate supplying the support function.

\subsection{From snapshots to a generator}\label{sec:pipeline}

The examples so far began with an estimate of the generator. In practice the estimate is the end of a pipeline. Initial states are prepared and evolved, their Pauli expectations are measured with a finite number of shots, the one-step propagator is fitted by least squares, and its logarithm is taken. Each stage adds an error. Some errors are physical, such as wrong initial states, drift and shot noise; others are introduced by the processing. The logarithm amplifies errors by $1/\Delta t$ and must choose a branch, a matter to which we return in Sec.~\ref{sec:aliases}. The regression adds a bias, which is easily overlooked.

\begin{figure*}[t]
  \centering
  \includegraphics[width=\textwidth]{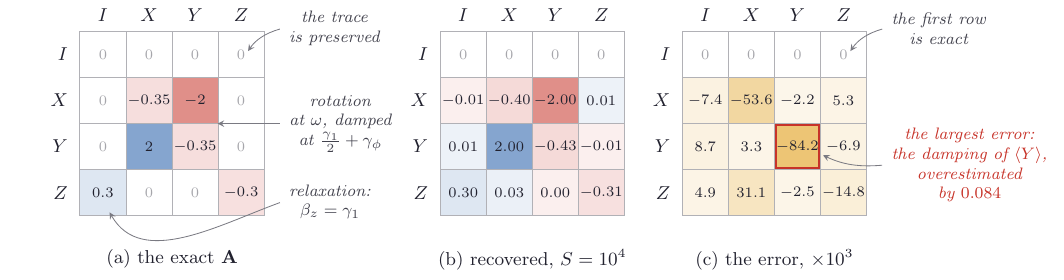}
  \caption{The generator $\Amat$ of the dynamics $\dot{\xvec}=\Amat\xvec$ of a qubit ($\omega=2$, $\gamma_1=0.3$, $\gamma_\phi=0.2$), in the basis $(I,X,Y,Z)/\sqrt2$, in which the first column of $\Amat$ carries the affine term, recovered by least squares from $4\times80$ noisy time steps with $S=10^4$ shots per expectation value. Positive entries are washed blue and negative ones red, the darker the larger. (a) The exact generator. The first row vanishes, since the trace is preserved; the first column carries the affine part due to relaxation towards $\ket0$; the $XY$ block is the rotation at the frequency $\omega$, damped at the rate $\gamma_1/2+\gamma_\phi=0.35$; and $A_{zz}=-\gamma_1$. (b) The recovered generator $\hat\Amat$, to two decimals; its relative error is $3.7\%$. (c) The error $\hat\Amat-\Amat$, in units of $10^{-3}$, the darker the larger. The first row is exact, since the trace is known. The largest error (ringed) is in the damping of $\langle Y\rangle$, overestimated by $0.084$. Over $200$ repetitions least squares overestimates both transverse dampings by $0.048$ on average, with a spread of $0.014$, a bias that falls as $1/S$.}
  \label{fig:bias}
\end{figure*}

The propagator is fitted as $\hat{\mathbf G}=\tilde X_1\tilde X_0^{+}$, where the columns of $\tilde X_0$ and $\tilde X_1$ are the noisy samples and their successors. The regressors $\tilde X_0$ are themselves noisy, which is the errors-in-variables problem of system identification~\cite{ljung1999system}: the noise in the regressors makes the fitted propagator contract, and the damping is overestimated. Figure~\ref{fig:bias} shows the effect for a qubit with $\omega=2$, $\gamma_1=0.3$ and $\gamma_\phi=0.2$, from $80$ steps of $\Delta t=0.05$ from each of four initial states and $S=10^4$ shots per expectation value. The recovered generator has a relative error of $3.7\%$, and its largest error is in the damping of $\langle Y\rangle$, overestimated by $0.084$. Over $200$ repetitions both transverse dampings are overestimated by $0.048$ on average, with a spread of only $0.014$. The bias falls as $1/S$, but at $S=10^4$ it is more than three times the statistical error. An overestimated dephasing rate adds a positive semidefinite term to the Kossakowski matrix and moves the estimate into the interior of the GKSL cone, where the certificate~\eqref{eq:distance} cannot see it. The same bias affects every one-step criterion with noisy regressors, including~\eqref{eq:loss_function_controlled_oqs} and~\eqref{eq:loss_function_simpson_rule_BDS}, and it must be removed by the estimator itself, for instance by the method of instrumental variables~\cite{ljung1999system}.

\section{What the data determine}\label{sec:recovery}

\subsection{The set of consistent generators}\label{sec:consistent}

Section~\ref{sec:single} took the estimate as given. With noisy data the question of identifiability~\cite{Parvaiz2025} becomes one of size: how large is the set of generators consistent with the data? Consider again the damped qubit, whose generator lies on the boundary of the GKSL cone. An experiment prepares one of $\ket0,\ket1,\ket+,\ket{+\imath}$ and measures the initial rate of change of one of $\langle X\rangle,\langle Y\rangle,\langle Z\rangle$, that is to say one entry of $\Amat\vec r_0+\sqrt2\,\bvec$, a linear function of the twelve parameters, with an error of standard deviation $0.01$. The twelve experiments are added one at a time, and each raises the rank of the data map by one. The generators consistent with the first $n$ experiments to within $\varepsilon=0.03$, and with a box of prior bounds, $\abs{\theta_j}\le3$ on the Hamiltonian and a bound of order one on the entries of $\gamma$, form a polytope $C_n$, which complete positivity, if imposed, cuts by the spectrahedron $\gamma\succeq0$. For each parameter its least and greatest values over $C_n$ are certified by a relaxation of order one, which is exact here: $624$ certificates in all. The widths $w_k$ bound the diameter of $C_n$ from above by $U=\norm{w}$, and the extremisers read off the pseudo-moments, which are points of $C_n$, bound it from below by the largest distance $L$ between two of them.

\begin{figure*}[t]
  \centering
  \includegraphics[width=\textwidth]{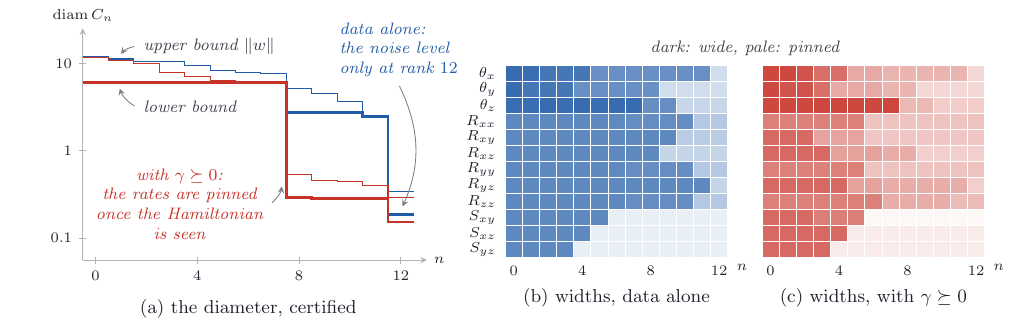}
  \caption{How the set of generators consistent with the data shrinks as experiments are added, for the damped qubit. Each experiment prepares one of $\ket0,\ket1,\ket+,\ket{+\imath}$ and measures the initial rate of change of one Pauli expectation; each raises the rank of the data map by one, and each is known to within $\varepsilon=0.03$. For every parameter, the least and the greatest value over the consistent generators are certified by a relaxation of order one, which is exact here. (a) The diameter of the consistent set lies between the two lines of each colour. With the data alone (blue) it stays at the size of the box until the twelfth experiment, when the rank is full, and then falls by more than an order of magnitude to the level of the noise. With complete positivity imposed (red) it falls at the eighth, as soon as the Hamiltonian is seen: the qubit does not heat, so its Kossakowski matrix is singular, and the cone pins the remaining rates, to within a width that shrinks like $\sqrt\varepsilon$ rather than like $\varepsilon$. (b), (c) The certified width of each parameter, darker for wider.}
  \label{fig:consistent}
\end{figure*}

Figure~\ref{fig:consistent} shows the result. With the data alone, $L=6$ for $n\le7$, since $\theta_z$ is not yet seen and is limited only by the box; for $8\le n\le11$ the rates are limited only by the box, and $2.47\le L\le U\le5.11$; and at $n=12$, when the data map has full rank, the diameter falls to the level of the noise, $0.19\le\operatorname{diam}C_{12}\le0.34$. With complete positivity imposed it falls already at $n=8$, to $0.29\le\operatorname{diam}C_8\le0.54$, as soon as the Hamiltonian is seen, for the cone pins every rate of a generator that lies on its boundary. The pinning is weaker than the data would be. The width it leaves shrinks like $\sqrt\varepsilon$, where the width left by the data shrinks like $\varepsilon$: dividing the noise and $\varepsilon$ by ten reduces the largest width at $n=8$ by a factor of $3.59$, and at $n=12$ by $9.99$. Complete positivity is thus a source of information as well as a constraint to be respected. Here it saves four of the twelve experiments, though only for a generator on the boundary of the cone, and at the price of a larger width.

\subsection{More levels, fewer preparations}\label{sec:levels}

The saving grows with the number of levels. Consider the ladder of Appendix~\ref{app:models}: $N$ levels of an anharmonic oscillator, which relax down the ladder, $\ket k\to\ket{k-1}$ at the rate $k\kappa$, and dephase, but do not heat. For $N=2$ it is the damped qubit. Its generator has $n+n^2=N^2(N^2-1)$ real parameters, from $12$ for a qubit to $1260$ for six levels, but there are only two jump operators, the lowering operator and the number operator, and the Kossakowski matrix has rank two whatever $N$. An experiment prepares a pure state, drawn at random from the Haar measure, and measures the initial rate of change of the whole coherence vector, $\Amat\xvec_0+\bvec$, which gives $n$ linear equations in the parameters. Least squares without constraints determines the parameters only when the data map has full column rank, that is to say from $K=N^2$ preparations, for $\Amat$ and $\bvec$ are determined if and only if the vectors $(1,\xvec_0)$ of the preparations span $\mathbb R^{n+1}$. With fewer preparations it returns the solution of least norm, which bears little relation to the truth. Positivity requires far fewer. The Kossakowski matrices of rank two form a set of dimension $4n-4$, the Hamiltonian adds $n$ parameters, and so for $N\ge3$ at least five preparations are needed by counting alone.

\begin{figure*}[t]
  \centering
  \includegraphics[width=\textwidth]{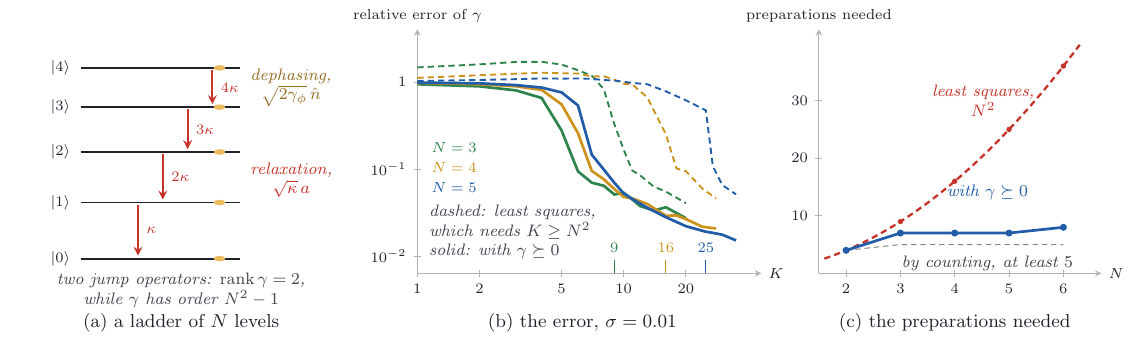}
  \caption{Positivity matters more, the more levels there are. (a) The ladder: $N$ levels of an anharmonic oscillator that relax down the ladder (red, at the rates $k\kappa$) and dephase (gold), but do not heat; its Kossakowski matrix, of order $N^2-1$, has rank two. (b) The relative error of the recovered Kossakowski matrix against the number $K$ of random preparations, each followed by a measurement of the initial rate of change of the whole coherence vector with errors of standard deviation $\sigma=0.01$; medians of $10$ data sets, for $N=3$ (green), $4$ (gold) and $5$ (blue). Dashed: least squares, which needs $K\ge N^2$ (the ticks at $9$, $16$ and $25$). Solid: least squares subject to $\gamma\succeq0$; beyond $K=N^2$ its error remains the smaller, by a factor that grows with $N$. (c) Without noise, the number of preparations after which every one of $10$ trials recovers the generator exactly: $N^2$ without positivity (red), and $4$, $7$, $7$, $7$ and $8$ with it (blue), for $N=2,\dots,6$; by counting, at least five are needed with it for $N\ge3$ (dashed).}
  \label{fig:levels}
\end{figure*}

Figure~\ref{fig:levels} shows what is achieved. Without noise, positivity recovers the generator exactly, to the tolerance of the solver, from $4$, $7$, $7$, $7$ and $8$ preparations for $N=2,\dots,6$, against $4$, $9$, $16$, $25$ and $36$ without it. With noise of standard deviation $\sigma=0.01$ in each measured rate, the error with the constraint falls to the level of the noise at about the same number of preparations, whatever $N$, while least squares waits for $N^2$. For five levels, seven preparations give a median relative error of $0.15$ with the constraint and $1.09$ without it. Nor does the advantage disappear once there are preparations enough for least squares. With $K=14$, $24$ and $35$ preparations, about one and a half times $N^2$, positivity divides the median error of $\gamma$ by $1.9$, $2.8$ and $3.4$ for $N=3$, $4$ and $5$, so that here too the gain grows with the number of levels. This is the phenomenon that Kalev, Kosut and Deutsch~\cite{kalev2015quantum} found in state tomography, where positivity alone acts as a prior of low rank. For identification it means that the number of experiments needed grows with the rank of the noise, and not with the number of parameters, which grows as $N^4$.

\subsection{Aliases as global minimisers}\label{sec:aliases}

Sampling at the interval $\tau$ determines an eigenvalue $\lambda$ of the generator only through $\ee^{\lambda\tau}$, and so its frequency only up to multiples of $2\pi/\tau$; the logarithm in the pipeline of Sec.~\ref{sec:pipeline} must choose a branch. In the language of optimisation, the misfit then has several global minimisers, one for each alias, and the moment relaxation returns all of them. For the damped qubit the complex coherence $\langle X\rangle+\imath\langle Y\rangle$ decays as $\ee^{\lambda t}$, with $\lambda=-\Gamma+\imath\omega$, $\omega=3$ and $\Gamma=1/T_2=0.5$. Write $z=\ee^{\lambda h}=u+\imath v$ for the step $h=0.4$. Samples at the interval $\tau_1=4h=1.6$ determine $\Lambda_1=z^4$, and samples at $\tau_2=5h=2.0$ determine $\Lambda_2=z^5$. We minimise $\abs{z^4-\Lambda_1}^2$, $\abs{z^5-\Lambda_2}^2$, or their sum, polynomials of degree $8$ and $10$ in $(u,v)$, over the disc $\abs{z}\le1$, which says only that the mode decays, by relaxations of order $4$, $5$ and $5$.

\begin{figure*}[t]
  \centering
  \includegraphics[width=\textwidth]{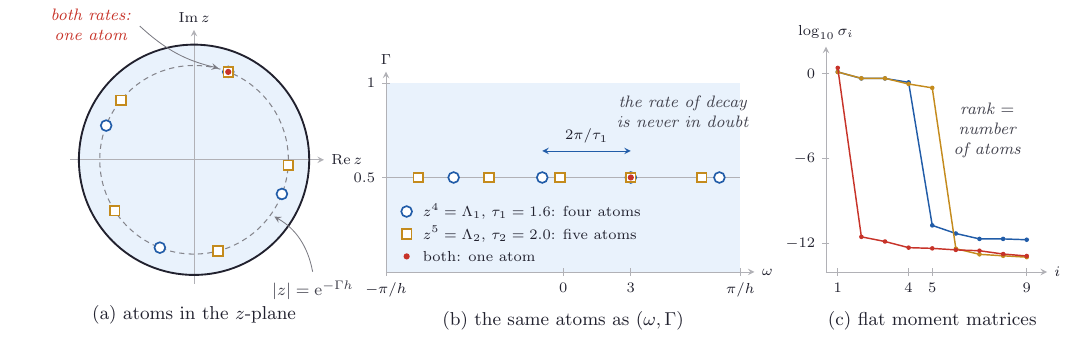}
  \caption{Aliasing seen as a problem with several global minima. The damped qubit ($\omega=3$, $\Gamma=0.5$) is sampled at the interval $\tau_1=1.6$, at $\tau_2=2.0$, or at both. With $h=0.4$ and the unknown $z=\ee^{\lambda h}$, the samples say $z^4=\Lambda_1$ and $z^5=\Lambda_2$, and the misfit $\abs{z^4-\Lambda_1}^2$, $\abs{z^5-\Lambda_2}^2$, or their sum, is minimised over the disc $\abs{z}\le1$ by the moment relaxation of order four, five and five. Every bound vanishes, and the global minimisers are read off the pseudo-moments as atoms. (a) The four atoms of $\tau_1$ (circles) and the five of $\tau_2$ (squares) lie on the circle $\abs{z}=\ee^{-\Gamma h}$; the two rates together leave one (red). (b) The same atoms as $(\omega,\Gamma)$: the frequency is determined only up to multiples of $2\pi/\tau$, the rate of decay exactly. (c) The singular values of the three moment matrices fall by about ten orders of magnitude after the fourth, the fifth and the first: the matrices are flat, and their ranks count the atoms.}
  \label{fig:aliases}
\end{figure*}

All three bounds vanish, and the three moment matrices are flat, of ranks $4$, $5$ and $1$ (Fig.~\ref{fig:aliases}c). Their atoms are the global minimisers: four for $\tau_1$, at $\omega=-4.85$, $-0.93$, $3$ and $6.93$; five for $\tau_2$, at $\omega=-6.42$, $-3.28$, $-0.14$, $3$ and $6.14$; and one, at $\omega=3.000$ and $\Gamma=0.500$, when the two rates are used together. Every atom agrees with the closed form $\Lambda^{1/n}\ee^{2\pi\imath k/n}$ to $10^{-6}$. This is the multirate condition for the logarithm, now with a certificate that no alias within the band $\abs{\omega}<\pi/h$ has been overlooked: the two combs of aliases, of spacings $2\pi/\tau_1$ and $2\pi/\tau_2$, meet again only after $2\pi/h$. The rate of decay is the same at every atom, and is never in doubt.

\section{Beyond the convex case}\label{sec:nonconvex}

\subsection{The order of a model}\label{sec:order}

Every model so far has been of the right form, with unknown numbers in it. In practice one fits a model of a chosen form, and the first question is whether any model of that form will do. A certified least misfit answers it: if the bound exceeds what the noise can explain, no model of the form fits, whatever the optimiser. Take the qubit with the hidden defect of Sec.~\ref{sec:boundary}, observed through $\langle\sigma_x\rangle$ after preparing $\ket+$, and through the population of $\ket1$ after preparing $\ket1$, at the $21$ times $t_k=0.3k$ with $S$ shots each, and fit two models, each with two parameters, by their one-step prediction error. The first, M1, is the qubit alone, $x_{k+1}=\lambda x_k$ and $P_{k+1}=\mu P_k$, a channel of amplitude damping and dephasing, which is completely positive if and only if
\begin{equation}
\begin{pmatrix}1&\lambda\\\lambda&\mu\end{pmatrix}\succeq0\quad\text{and}\quad\mu\le1,
\end{equation}
the wedge $T_2\le2T_1$ in discrete time; its fit is a convex problem with an LMI. The second, M2, has one hidden mode. In the sector with a single excitation the amplitudes of the qubit and of the defect evolve linearly, so that $x_{k+1}=a_1x_k+a_2x_{k-1}$ and, since $P$ is the square of the amplitude,
\begin{equation}
P_{k+1}=(a_1^2+a_2)P_k+(a_1^2a_2+a_2^2)P_{k-1}-a_2^3P_{k-2}.
\end{equation}
The defect may only lose the excitation, which confines the roots of $s^2-a_1s-a_2$ to the closed unit disc, that is to say $(a_1,a_2)$ to the triangle $\abs{a_1}\le1-a_2$, $a_2\ge-1$. The misfit of M2 is a polynomial of degree six in $(a_1,a_2)$, and it is not convex. We bracket its minimum between the bound of order three and a local solution, found by Powell's method COBYLA~\cite{powell1994direct} from the best point of a grid on the triangle. In all $66$ cases computed the two agree to $10^{-8}$, and the pseudo-moments of the first order coincide with the local minimiser, so that the relaxation is exact.

\begin{figure*}[t]
  \centering
  \includegraphics[width=\textwidth]{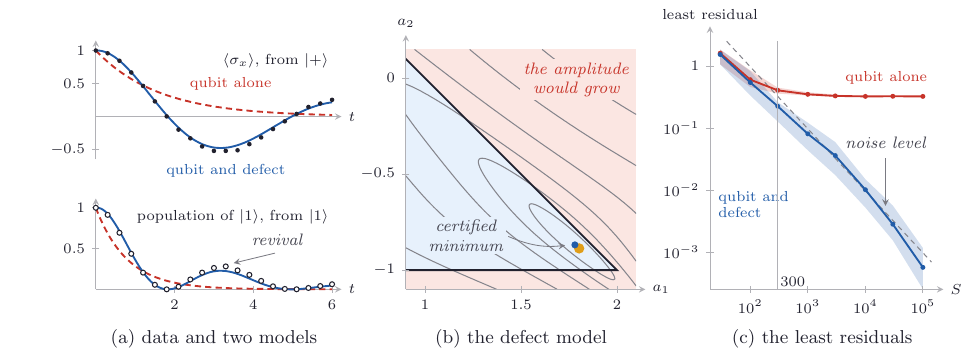}
  \caption{The order of a model, decided by certified residuals. The qubit with a hidden defect is observed through $\langle\sigma_x\rangle$ after preparing $\ket+$, and through the population of $\ket1$ after preparing $\ket1$, at $21$ times with $S$ shots each. Two models, each with two parameters, are fitted by their one-step prediction error. The first is the qubit alone, a Markovian channel that is completely positive if and only if $\left[\begin{smallmatrix}1&\lambda\\\lambda&\mu\end{smallmatrix}\right]\succeq0$ (red), a convex problem with an LMI. The second is the qubit with one hidden mode, whose amplitude may only decay (blue); its misfit, of degree six, is bracketed by the bound of order three and a local solution, which agree to $10^{-8}$. (a) The data for $S=10^4$, with the free run of each fitted model. The Markovian qubit, pinned to the edge $T_2=2T_1$, can only decay, while the model with the defect follows the change of sign and the revival; its slight shortfall is the bias of the one-step criterion. (b) The residual of the second model over the triangle of decaying amplitudes, in contours half a decade apart, with its certified minimiser (blue) next to the truth (gold). (c) The least residuals against $S$, medians of $8$ data sets with their range. The Markovian qubit levels off at $0.32$, the residual of noiseless data, while the model with the defect follows the noise level (dashed), the expected residual of the true model. They part where the noise level crosses $0.32$, at about $300$ shots.}
  \label{fig:order}
\end{figure*}

Figure~\ref{fig:order} shows the outcome. M1 contains no model with a hidden mode, while M2 contains the Markovian qubits without dephasing ($a_2=0$); both have two parameters, and what differs is the order. On noiseless data the least residual of M1 is $0.32$ and that of M2 is $0$. With few shots the two models do equally well. The noise level, the expected residual of the true model, crosses $0.32$ at about $300$ shots, and beyond that the best Markovian qubit stays at the residual of the noiseless data while M2 follows the noise down. With fewer shots per time the defect cannot be seen in these data; with more, no Markovian model of the qubit will do, and the certificate says so whatever the optimiser. The best Markovian qubit lies on the edge $\lambda^2=\mu$ of the wedge, so that least squares without the matrix inequality would have put it outside. The landscape of M2 has, as it happens, a single minimum, which a local method finds as well; it is the certificate that tells us so.

\subsection{Distances to the classes of dynamics}\label{sec:divisibility}

Markovianity is not one property but a hierarchy~\cite{rivas_14, LI20181, wolf2008assessing}. The semigroups, $\Phi_t=\ee^{t\mathcal L}$ with a constant GKSL generator, lie inside the CP-divisible families, whose intermediate maps $\Phi_{t,s}$ are channels, and these lie inside the P-divisible families, whose intermediate maps are positive. Membership of each class is a matrix inequality on the generator at each instant, and the distance of recorded dynamics from a class is again a problem of the kind~\eqref{eq:distance}. Let a family be recorded as maps $\Phi_k=\Phi(k\Delta t)$, written as $4\times4$ affine matrices on Bloch vectors, and compare its motion $D_k=(\Phi_{k+1}-\Phi_k)/\Delta t$ with $G_k\Phi_k$, where $G_k=G$ is one GKSL generator for all the steps (a semigroup), or a GKSL generator at each step (a CP-divisible family), or, at each step, a generator $(\Amat_k,\vec b_k)$ of the Bloch vector whose flow keeps the Bloch ball (a P-divisible family). The last condition, $\vec r\cdot(\Amat_k\vec r+\vec b_k)\le0$ for every unit vector $\vec r$, becomes by the S-lemma the LMI
\begin{equation}\label{eq:pdiv}
\begin{pmatrix}\lambda_kI-\tfrac12(\Amat_k+\Amat_k^\top)&-\tfrac12\vec b_k\\-\tfrac12\vec b_k^\top&-\lambda_k\end{pmatrix}\succeq0
\end{equation}
in $(\Amat_k,\vec b_k,\lambda_k)$. The least mean-square residuals $\frac1K\sum_k\norm{D_k-G_k\Phi_k}_F^2$, as fractions of the motion, are the distances to the three classes; they are convex problems with LMIs of order $6$, $6$ and $4$, and the last two split over the steps. Where the forward difference $D_k\Phi_k^{-1}$ itself lies in a class, the distance of that step is zero and attained. These zeros are exact, for the forward difference respects the hierarchy: $(\Lambda-\mathrm{id})/\Delta t$ generates channels if the transfer map $\Lambda=\Phi_{k+1}\Phi_k^{-1}$ is a channel, and positive maps if $\Lambda$ is positive.

\begin{figure*}[t]
  \centering
  \includegraphics[width=\textwidth]{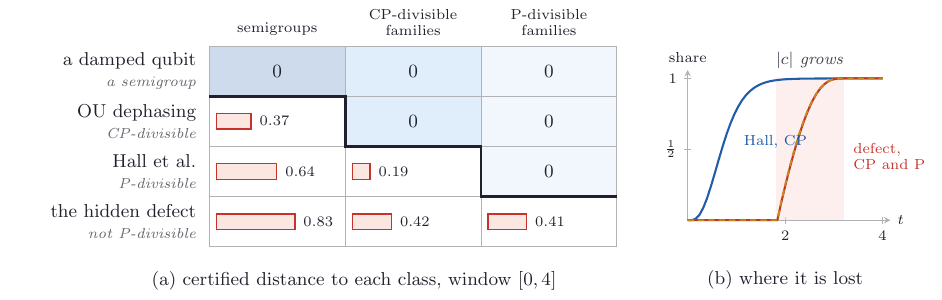}
  \caption{The hierarchy of Markovian dynamics, certified, for four families of qubit dynamics: the damped qubit, dephasing by Ornstein--Uhlenbeck (OU) noise, the Pauli dynamics of Hall et al.~\cite{Hall2014}, and the qubit with a hidden defect. (a) For each family, the least residual with which a semigroup, a CP-divisible family or a P-divisible family reproduces the motion of its maps over $[0,4]$, as a fraction of that motion. The positive entries are certified lower bounds from matrix inequalities of order $6$, $6$ and $4$; the zeros are attained. The zeros form the staircase of the nested classes. (b) The cumulative share of the distances to the CP- and the P-divisible families, in time. The dynamics of Hall et al.\ leaves CP-divisibility from the first step. The defect leaves both classes only while $\abs{c(t)}$ grows (shaded).}
  \label{fig:divisibility}
\end{figure*}

Figure~\ref{fig:divisibility} shows the distances for four families of qubit dynamics over the window $[0,4]$, with $\Delta t=0.08$ (Appendix~\ref{app:models}): the damped qubit, a semigroup; dephasing by Ornstein--Uhlenbeck noise, CP-divisible but not a semigroup; the Pauli dynamics of Hall et al.~\cite{Hall2014}, P-divisible but not CP-divisible; and the qubit with a hidden defect, not even P-divisible. The zeros, which are attained, form the staircase of the nested classes, and the positive entries are certified lower bounds. The computation also tells us where in time a family leaves its class. The dynamics of Hall et al.\ leaves the CP-divisible families from its first step, while the defect leaves both divisible classes during the intervals in which $\abs{c(t)}$ grows.

\section{Physicality at every bias}\label{sec:sparsity}

\begin{figure*}[t]
  \centering
  \includegraphics[width=\textwidth]{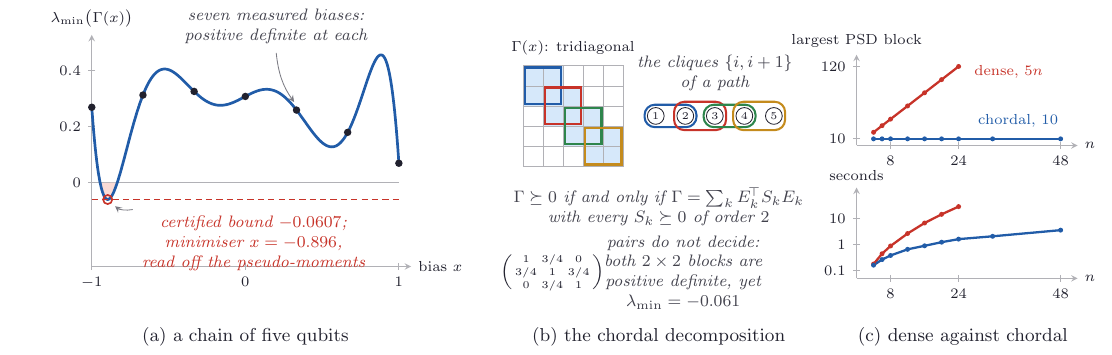}
  \caption{Is an identified noise model physical at every bias? Correlated dephasing on a chain of qubits, with a tridiagonal Kossakowski matrix $\Gamma(x)$ whose entries are polynomials in a bias $x\in[-1,1]$, as a fit to measurements might give: the local rates $1-0.1x$ on the diagonal, and correlations $c(x)$ between neighbours. (a) For five qubits the least eigenvalue of $\Gamma(x)$ is positive at each of the seven biases at which the model was checked (dots), but it falls to $-0.061$ between the first two, where $c$ rises to $0.66$. Every $2\times2$ principal block of $\Gamma(x)$ is positive definite at every bias. The sparse SOS relaxation~\eqref{eq:robust} of order $4$ certifies the lower bound $-0.0607$ on the whole interval (dashed), equal to the true minimum, and the pseudo-moments return the minimiser $x=-0.896$ (ring). (b) The pattern of $\Gamma$ is a path, whose maximal cliques are the pairs $\{i,i+1\}$. A matrix with this pattern is positive semidefinite if and only if it is a sum of positive semidefinite $2\times2$ blocks on the cliques, which share the diagonal between them~\cite{grone1984positive, AGLER1988101}, and the chordal decomposition of~\cite{Zheng2023} applies this to polynomial matrices. Pairs alone do not decide: both $2\times2$ blocks of the matrix shown are positive definite, yet its least eigenvalue is $-0.061$. (c) The largest positive semidefinite block of the certificate, and the time SCS takes, against the number of qubits. The dense relaxation needs one block of order $5n$, the chordal one $n-1$ blocks of order $10$, and the two give the same bound wherever both are computed.}
  \label{fig:biassweep}
\end{figure*}

A noise model is often identified as a function of a control parameter, such as a flux bias or a detuning, by fitting polynomials to measurements made at a few values of it. That the fitted model is physical at those values does not make it physical in between, and the proper test is a PMI in the parameter. Consider correlated dephasing on a chain of $n$ qubits, with the Lindblad operators $Z_1,\dots,Z_n$ and a tridiagonal Kossakowski matrix $\Gamma(x)$ whose entries are polynomials in a bias $x\in[-1,1]$: local rates $\kappa(x)=1-0.1x$ on the diagonal and correlations $c(x)$ between neighbours beside it (Appendix~\ref{app:models}). It is not enough to check pairs of neighbours. The matrix with ones on the diagonal and $\frac34$ beside it has the least eigenvalue $1-\frac34\sqrt2<0$, although both its $2\times2$ principal blocks are positive definite. The least eigenvalue of $\Gamma(x)$ over the interval is bounded from below by
\begin{equation}\label{eq:robust}
\begin{aligned}
\max_{t,\,S_0,\,S_1}\ t\quad\text{s.t.}\quad &\Gamma(x)-tI=S_0(x)+(1-x^2)\,S_1(x),\\
&S_0,S_1\ \text{SOS matrices},
\end{aligned}
\end{equation}
the robust form of the hierarchy of~\cite{scherer2006matrix}. The pattern of $\Gamma$ is a path, which is chordal, with the pairs $\{i,i+1\}$ as its maximal cliques, and $S_0$ and $S_1$ may be split into $2\times2$ blocks on the cliques~\cite{Zheng2023}.

In Fig.~\ref{fig:biassweep} the model of five qubits is positive definite at each of the seven biases at which it was fitted, with least eigenvalues between $0.07$ and $0.33$, but its least eigenvalue falls to $-0.061$ between the first two biases, where $c$ rises to $0.66$. Every $2\times2$ principal block of $\Gamma(x)$ is positive definite at every bias, so that a check of pairs of qubits would pass. The sparse certificate of order four gives the bound $-0.0607$, equal to the true minimum, and the pseudo-moments return the minimiser $x=-0.896$. The dense relaxation needs one positive semidefinite block of order $5n$, the chordal one $n-1$ blocks of order $10$. The two give the same bound wherever both were computed, up to $n=24$, and the chordal relaxation continues to $n=48$ (Fig.~\ref{fig:biassweep}c).


\section{Conclusion}\label{sec:conclusion}

We have formulated the identification of Markovian open quantum systems as optimisation under polynomial matrix inequalities, and solved the resulting problems by the moment--SOS hierarchy and its sparse variants. The constraint $\gamma\succeq0$ is then imposed as it stands, and every computation returns a lower bound together with pseudo-moments. The bounds turn questions that are usually settled by the success or failure of a local solver into certificates: whether any GKSL generator reproduces an estimate, how large the set of generators consistent with the data is, how many global minimisers the data admit, whether any model of a given order fits, how far recorded dynamics lie from the semigroups and the divisible families, and whether a model fitted at a few biases is physical at all of them. Positivity is, besides, a source of information. For a qubit on the boundary of the GKSL cone it reduces the error of the dissipative parameters, and for a ladder of $N$ levels whose noise is due to a few jump operators it reduces the number of preparations needed from $N^2$ to a number that hardly grows with $N$.

Several limitations remain. Most of our examples are small, and apart from those of Secs.~\ref{sec:aliases}, \ref{sec:order} and~\ref{sec:sparsity} they are convex, so that the relaxation of order one is exact; the dense relaxations grow quickly with the number of qubits; the bounds are certificates only to the accuracy of the solver; and the first stage of the pipeline, the estimate of the generator from snapshots, carries a bias that the certificate cannot see. Three extensions seem to us the most pressing: the identification of generators of $N$ qubits with local dissipation, where the chordal decomposition applies to the GKSL constraint itself; the controlled case, where the propagator $\exp[(\Amat+\sum_k\Nmat_ku_k)\Delta t]$ makes the problem genuinely polynomial~\cite{Parvaiz2025}; and fits over many steps by the lifting of the intermediate states~\cite{balada2026composition}, which keeps the relaxation small for long records.

The scripts that generate the figures are in the directory \texttt{code} that accompanies this paper, and use \texttt{pysparsepmi}~\cite{pysparsepmi}. 


\section*{Disclaimer}

This paper was prepared for information purposes
and is not a product of HSBC Bank Plc. or its affiliates.
Neither HSBC Bank Plc. nor any of its affiliates make
any explicit or implied representation or warranty, and
none of them accept any liability in connection with
this paper, including, but not limited to, the completeness,
accuracy, reliability of information contained herein and
the potential legal, compliance, tax, or accounting effects
thereof.

\appendix

\section{Models used in the examples}\label{app:models}

\emph{The damped qubit.} $H=\frac\omega2\sigma_z$ with $\omega=3$, relaxation towards $\ket0$ with the jump operator $\sqrt{\gamma_1}\,\sigma_-$, $\sigma_-=\ket0\bra1$, at the rate $\gamma_1=0.2$, and pure dephasing $\frac{\gamma_\phi}{2}(\sigma_z\rho\sigma_z-\rho)$ at the rate $\gamma_\phi=0.4$, so that $1/T_1=0.2$ and $1/T_2=0.5$. In the basis $\sigma_j/\sqrt2$, $\theta_z=3/\sqrt2$, the other components of $\thvec$ vanish, and the Kossakowski matrix has the eigenvalues $0$, $0.2$ and $0.4$.

\emph{The relaxation-limited qubit.} No Hamiltonian in the rotating frame, $\gamma_1=1/T_1=0.2$ and $\gamma_\phi=0.005$, so that $1/T_2=0.105$.

\emph{The qubit of Fig.~\ref{fig:bias}.} $H=\frac\omega2\sigma_z$ with $\omega=2$, relaxation at $\gamma_1=0.3$ and dephasing at $\gamma_\phi=0.2$; trajectories of $80$ steps of $\Delta t=0.05$ from $\ket0,\ket1,\ket+,\ket{+\imath}$, each expectation value corrupted by Gaussian noise of standard deviation $1/\sqrt S$.

\emph{The ladder of Sec.~\ref{sec:levels}.} $H=\omega\hat n+\frac\alpha2\hat n(\hat n-1)$ on $N$ levels, with $\omega=3$ and $\alpha=-0.3$, and the jump operators $\sqrt\kappa\,a$ and $\sqrt{2\gamma_\phi}\,\hat n$, where $a$ is the lowering operator and $\hat n=a^\dagger a$, with $\kappa=0.2$ and $\gamma_\phi=0.4$. For $N=2$ this is the damped qubit, but for the sign of $\omega$. The Kossakowski matrix has rank two, and its nonzero eigenvalues grow with $N$, being $0.2$ and $0.4$ for $N=2$ and $2$ and $8$ for $N=5$.

\emph{The qubit with a hidden defect.} The qubit S exchanges its excitation with a two-level defect T, which decays into a bath:
\begin{equation}
H=-\tfrac\omega2(Z_S+Z_T)+g\,(\sigma^+_S\sigma^-_T+\sigma^-_S\sigma^+_T),\qquad L=\sqrt\kappa\,\sigma^-_T,
\end{equation}
with $g=1$, $\kappa=0.8$, and the defect initially in $\ket0$. In the frame rotating at $\omega$ the amplitude left in the qubit is
\begin{equation}
\begin{aligned}
c(t)&=\ee^{-\kappa t/4}\Big(\cos Wt+\frac{\kappa}{4W}\sin Wt\Big),\\
W&=\sqrt{g^2-\kappa^2/16},
\end{aligned}
\end{equation}
which changes sign at $t=1.81$. The reduced dynamics of the qubit is amplitude damping with the amplitude $c(t)$, with the time-local rate $\gamma(t)=-2\,\frac{d}{dt}\ln\abs{c(t)}$, which is negative while $\abs{c(t)}$ grows.

\emph{Ornstein--Uhlenbeck dephasing.} The coherence decays as $\exp[-b^2\tau(t-\tau(1-\ee^{-t/\tau}))]$, with $b=1$ and $\tau=0.5$, at the rate $\gamma(t)=b^2\tau(1-\ee^{-t/\tau})$, which is positive but depends on time.

\emph{The dynamics of Hall et al.~\cite{Hall2014}.} The Pauli master equation with the rates $\gamma_1=\gamma_2=1$ and $\gamma_3(t)=-\tanh t$, whose maps scale the Bloch vector by $\lambda_1=\lambda_2=(1+\ee^{-2t})/2$ and $\lambda_3=\ee^{-2t}$. Every map is a channel and every sum of two rates is nonnegative, but $\gamma_3<0$.

\emph{The chain of Sec.~\ref{sec:sparsity}.} $\Gamma_{ii}(x)=\kappa(x)=1-0.1x$ and $\Gamma_{i,i+1}(x)=c(x)=0.40+0.08x^2+b\,w(x)$, with $w(x)=\prod_{k=1}^7(x-x_k)$ vanishing at the seven biases $x_k=-1,-\frac23,\dots,1$, and $b$ chosen so that $b\max_{[-1,1]}w=0.20$. Since $\Gamma(x)$ is tridiagonal and Toeplitz, $\lambda_{\min}(\Gamma(x))=\kappa(x)-2\abs{c(x)}\cos\frac{\pi}{n+1}$.

\section{Complexity of the examples}\label{app:complexity}

\begin{proposition}\label{prop:cvx}
The examples classified as convex minimise $c^\top z$ or $\norm{Lz-b}^2$ subject to LMIs, linear inequalities and at most one ball. If the feasible set has nonempty interior and the optimal set is bounded, each is solvable to accuracy $\varepsilon$ in time polynomial in the number of unknowns, the order of the LMIs and $\log(1/\varepsilon)$; with linear constraints only, it is solvable exactly in polynomial time.
\end{proposition}
\begin{proof}
The objectives are convex, and the feasible set is the preimage of the cone of positive semidefinite matrices under an affine map intersected with half-spaces and a ball, hence convex. Interior-point methods then give the bound~\cite{nesterov1994interior}, and an LP is solvable in polynomial time~\cite{khachiyan1979polynomial}. For~\eqref{eq:distance} the optimal set is a single point, since the map~\eqref{eq:map} is injective and the objective is strongly convex; for the support function it is bounded because the region~\eqref{eq:region} lies in a ball. A $2\times2$ LMI is a second-order cone constraint. Exact SDP feasibility in the bit model is not known to lie in NP~\cite{ramana1997exact}, whence the qualifier $\varepsilon$. For $N\ge3$ the state space is not a ball, the S-lemma step that gives~\eqref{eq:pdiv} fails, and deciding whether a map is positive amounts to minimising a biquadratic form over a product of unit spheres, which is NP-hard~\cite{ling2009biquadratic}.
\end{proof}

\begin{proposition}\label{prop:ncvx}
Minimising a polynomial of degree $d$ over the unit ball ($d\ge4$) or over a polytope ($d\ge2$) is NP-hard when the number of unknowns is not fixed, and solvable in time polynomial in $d$ and the bit size when it is. The misfits $\abs{z^4-\Lambda_1}^2$ and $\abs{z^5-\Lambda_2}^2$ over the disc are not convex.
\end{proposition}
\begin{proof}
A matrix $Q$ is copositive if and only if $q(y)=\sum_{ij}Q_{ij}y_i^2y_j^2\ge0$ on the unit ball, and to decide copositivity is co-NP-complete~\cite{murty1987some}; multiplying $q$ by $\norm{y}^{2k}$ preserves its sign and gives every even $d\ge4$. Over a polytope the case $d=2$ is NP-hard~\cite{pardalos1991quadratic}, and multiplying by $(1+\norm{y}^2)^k$ raises the degree. For a fixed number of unknowns the critical values are computable in time polynomial in $d$~\cite{basu1996combinatorial}. The flat moment matrices of Sec.~\ref{sec:aliases} certify four and five isolated global minimisers~\cite{curto2005truncatedkmomentproblemsvariables,henrion2005detecting}; the minimisers of a convex function over a convex set form a convex set, which a finite set of at least two points is not.
\end{proof}

\begin{proposition}\label{prop:bias}
For $\Gamma(x)$ of degree seven in $x$, the bound~\eqref{eq:robust} of order four equals $\min_{x\in[-1,1]}\lambda_{\min}\Gamma(x)$. For $x\in[-1,1]^k$ with $k$ not fixed, the problem is NP-hard already for a $1\times1$ matrix.
\end{proposition}
\begin{proof}
For each $x$ the constraint $\Gamma(x)-tI\succeq0$ is an LMI in $t$, so the feasible set in $t$ is convex. Let $t^\star$ be the minimum. By the representation of nonnegative definite matrix polynomials on a compact interval~\cite{dette2002matrix}, after an affine change of variable, $\Gamma(x)-t^\star I=(1+x)A(x)+(1-x)B(x)$ with SOS matrices $A$ and $B$ of degree six. Since $2(1\pm x)=(1\pm x)^2+(1-x^2)$, this is $S_0(x)+(1-x^2)S_1(x)$ with the SOS matrices $S_0=\tfrac12[(1+x)^2A+(1-x)^2B]$ of degree eight and $S_1=\tfrac12(A+B)$ of degree six, so $t^\star$ is feasible in~\eqref{eq:robust} at order four. Matching coefficients is linear in $t$ and the Gram matrices, so~\eqref{eq:robust} is an SDP. For hardness, take $\Gamma=q$ of Prop.~\ref{prop:ncvx} on the box.
\end{proof}

\section{Notation}\label{app:notation}

\begin{center}
\begin{tabular}{lp{5.2cm}}
\hline\hline
Symbol & Meaning\\\hline
$N$ & Dimension of the Hilbert space \\
$n = N^{2} - 1$ & Dimension of the Lie algebra $\liesu[N]$ \\
$\{F_j\}$ & Orthonormal basis of traceless Hermitian matrices \\
$\thvec \in \mathbb{R}^{n}$ & Parameters of the Hamiltonian \\
$\gamma=R+\imath S$ & Kossakowski matrix; $\gamma\succeq0$ for complete positivity \\
$R$, $S$ & Its real symmetric and real antisymmetric parts \\
$\xvec$ & Coherence vector, $x_j=\Tr(F_j\rho)$ \\
$\vec r=\sqrt2\,\xvec$ & Bloch vector of a qubit \\
$\Amat$, $\bvec$ & System matrix and affine term of~\eqref{eq:lds} \\
$\Nmat_j$, $u_j$ & Control matrices and controls \\
$\mathbf G$, $\Delta t$ & One-step propagator and sampling interval \\
$\varrho$ & Squared distance to the GKSL cone,~\eqref{eq:distance} \\
$K$ & Number of preparations \\
$L_y$, $M_d(y)$ & Riesz functional; moment matrix of order $d$ \\
$M_{d-d_G}(Gy)$ & Localising matrix of the PMI $G(x)\succeq0$ \\
\hline\hline
\end{tabular}
\end{center}

\bibliographystyle{amsplain}
\bibliography{formulation_refs}

\end{document}